\documentclass[prb,reprint,a4paper,showpacs,citeautoscript,floatfix]{revtex4-2}

\pdfoutput=1
\usepackage[charter]{mathdesign}
\usepackage{amsmath}
\usepackage[pdftex]{graphicx}
\usepackage{microtype}
\usepackage{bm}\let\vec\bm

\usepackage[svgnames]{xcolor}
\usepackage[
	colorlinks=True,linkcolor=DarkRed,citecolor=ForestGreen,urlcolor=MediumBlue,
	pdfstartview=FitH,bookmarks=False,pdfpagemode=UseNone
]{hyperref}

\begin{document}

\title{Off-diagonal spectral functions and self-energies and their relevance in photoemission}

\author{Christophe Berthod}
\affiliation{Department of Quantum Matter Physics, University of Geneva, 24 quai Ernest-Ansermet, 1211 Geneva, Switzerland}
\affiliation{Geneva Quantum Center, University of Geneva, 1211 Geneva, Switzerland}

\date{December 24, 2026}

\begin{abstract}

The analysis of many-body interaction effects in the photoemission spectrum of correlated multiband systems often assumes a band-diagonal self-energy. At band crossings, however, this notion looses meaning and a consistent description must include off-diagonal self-energies. Likewise, band-diagonal spectral functions are meaningless at band crossings and off-diagonal spectral functions must be considered. We describe the general properties of off-diagonal spectral functions and show that, within the one-step golden-rule description of photoemission, they do contribute in general to the measured signal. We illustrate how the off-diagonal spectral functions change the spectral intensity in the vicinity of band crossings, using a one-dimensional model and a multiband electron-phonon self-energy. We finally include the photoemission matrix elements in this model and show how the properties of the final state control the amount of off-diagonal spectral weight in the observable signal.

\end{abstract}

\maketitle

\section{Introduction}

Angle-resolved photoemission spectroscopy (ARPES) measures the single-electron excitations with momentum and energy sensitivity \cite{Damascelli-2003, Lu-2012, Yang-2018, Sobota-2021, Zhang-2022-1}. Steady progress in resolution has made it possible to distinguish bands and Fermi-surface sheets in complex materials for studying band-dependent properties. The band-resolved superconducting gaps in the archetypical multiband MgB$_2$ \cite{Tsuda-2003} and iron-pnictides \cite{Ding-2008, Terashima-2009, Richard-2015} provide striking examples. Several observations of band-specific renormalizations by interactions have also been reported \cite{Yi-2015, Liu-2015, Tamai-2019}. As the quantity encoding the effects of interactions on the theory side is the self-energy, it is crucial to extract this information from ARPES data \cite{vanWaas-2026}. This is a difficult inverse problem that encounters one additional obstacle in general multiband materials, because the self-energy becomes a matrix that is not diagonal in any basis. The off-diagonal self-energy components play a key role in certain phenomena, like spectral-weight transfer between quasiparticle bands \cite{Hellsing-2018}, charge-density wave gap opening \cite{Nicholson-2020}, exciton condensate formation \cite{Mori-2025}, or band inversion in topological insulators \cite{Aguilera-2013}. Other problems were they likely play a role as well include hybridization gaps in heavy-fermions \cite{Leuenberger-2018, Kurleto-2021} or $4d$ transition metals \cite{Kim-2022}, and plasmaron formation in doped graphene \cite{Bostwick-2010, Zhang-2021}.

On the theory and numerical fronts, significant progress has been accumulated towards the first-principles microscopic evaluation of interaction effects beyond mean field \cite{Onida-2002, Kotliar-2006, Giustino-2017}. While traditional density-functional theory provides band structures, its extensions can in principle predict response functions that can be compared directly with experimental outcomes. As these calculations represent a formidable numerical challenge, simplifications are still necessary. Perhaps the most ubiquitous simplification used in all practical implementations \cite{Lee-2023, Gonze-2020, Giannozzi-2017, Abramovitch-2023, Lihm-2026} is to consider the self-energy as diagonal in the band basis. One of the purposes of this paper is to underline and illustrate the fact that the assumption of a band-diagonal self-energy and ensuing band-diagonal spectral function can lead to erroneous predictions for the ARPES intensities near band crossings. The off-diagonal contributions should be less important away from crossings. For instance, diagonal self-energies of Sr$_2$RuO$_4$ were extracted from ARPES data in Ref.~\cite{Tamai-2019} and the off-diagonal self-energies computed using dynamical mean-field theory were found to represent only $\sim10$--$20$\% of the diagonal ones.

It was shown in a recent study, using one-dimensional models with electron-phonon interaction, that the interplay of photoemission matrix elements and off-diagonal self-energies in the formation of the ARPES signal complicates the extraction of the self-energy matrix from experimental data \cite{Yam-2025}. Off-diagonal spectral functions were not considered---likely without severe consequences, as the chosen electronic structure had no band crossing. We will follow a similar route, i.e., use a one-dimensional two-band model with electron-phonon self-energy, to demonstrate that off-diagonal spectral functions are important and alter the phenomenology of ARPES intensities near band crossings, participate as well in a subtle interplay with the photoemission matrix elements, and thus complicate the interpretation of ARPES experiments even further.

\begin{figure}[b]
\includegraphics[width=0.9\columnwidth]{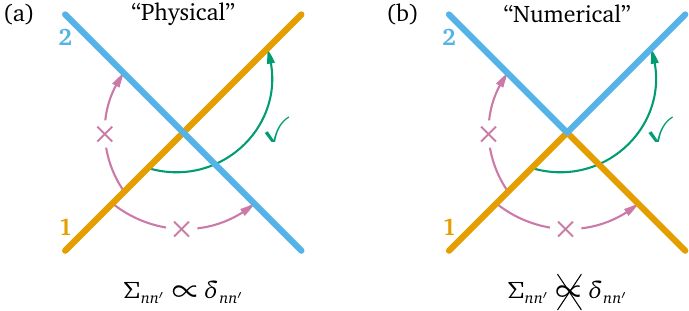}
\caption{\label{fig:crossing}
(a) Physical band labeling at an accidental crossing and examples of permitted (green) or forbidden (purple) processes consistent with a band-diagonal self-energy. (b) Numerical labeling---as typically returned by diagonalization routines---with the same physical processes. If the self-energy is diagonal with the physical labeling, it is not diagonal with the numerical labeling.
}
\end{figure}

Band crossings require one to make a choice in the labeling of bands. Quite obviously, if the self-energy is diagonal with one choice of the band labeling, it cannot be diagonal with another choice (Fig.~\ref{fig:crossing}). Nonetheless, the physical observables cannot depend on this labeling convention. We are lead to the conclusion that the seemingly innocuous act of numbering the bands in a crystal actually has consequences about the assumptions that we are allowed to make about the self-energy. This reminds the problem encountered when building Wannier functions, which requires following bands across the Brillouin zone and involves arbitrariness at accidental degeneracies. The problem is solved by treating all crossing bands together as a whole and providing maximal localization as an additional criterion to remove the arbitrariness \cite{Marzari-2012}. There is no intrinsic arbitrariness in the case of the self-energy, as the complete microscopic theory is immune to changes in the labeling convention. The arbitrariness appears when approximations break this immunity. Empirical or approximate self-energies are often used to analyze ARPES data \cite{Norman-1998, Damascelli-2003, Kordyuk-2005, Veenstra-2010, vanWaas-2026}. For this approach to be meaningful near band crossings, the model should be robust against changes in labeling conventions, which requires the self-energy to possess off-diagonal terms. However, there is not much intuition available for such terms.

Together with off-diagonal self-energies come off-diagonal spectral functions. These must be distinguished from off-diagonal \emph{matrix elements} effects arising from the coherent mixing of orbitals, which have been called ``orbital interference'' in the ARPES literature \cite{Rostami-2019, Beaulieu-2020, Yen-2024}. The interaction-induced off-diagonal spectral functions are occasionally mentioned \cite{Verhoff-2026}, but generally dropped although they \emph{do} contribute to the photoemission signal. Within the one-step (golden-rule) description of photoemission \cite{Pendry-1976}, the intensity measured at photoelectron wavevector $\vec{p}$ is
\begin{equation}\label{eq:I(p)}
	I(\vec{p})=\frac{2\pi}{\hbar}\sum_{\alpha\beta}
	\Delta^{}_{\vec{p}\alpha}\Delta^*_{\vec{p}\beta}
	A^<_{\alpha\beta}(E_{\vec{p}}-h\nu).
\end{equation}
For completeness and clarity of notation, this formula is derived in Appendix~\ref{app:I(p)}. Here $E_{\vec{p}}$ is the photoelectron energy, $h\nu$ is the photon energy, $\Delta_{\vec{p}\alpha}$ is the matrix element of the light-matter interaction between the photoelectron wavefunction indexed by $\vec{p}$ and another one-particle state indexed by $\alpha$, and $A^<_{\alpha\beta}(E)$ is the lesser spectral function (see Apps.~\ref{app:I(p)} and \ref{app:G><R}). The indices $\alpha$ and $\beta$ refer to two wavefunctions $\varphi_{\alpha}(\vec{r})$ and $\varphi_{\beta}(\vec{r})$ taken from any complete set of one-electron states \footnote{$\alpha$ and $\beta$ are state indices, not band indices. To specialize Eq.~(\ref{eq:I(p)}) for a basis of Bloch waves, replace $\alpha$ by $(\vec{k}n)$, where $\vec{k}$ is a wavevector in the first Brillouin zone and $n$ a band index, and $\beta$ by $(\vec{k}'n')$. If the many-body interactions preserve crystal momentum, then $A_{\vec{k}n\vec{k}'n'}(E)=\delta_{\vec{k}\vec{k}'}A_{\vec{k}n\vec{k}n'}(E)$, which we denote $A_{nn'}(\vec{k},E)$ in Secs.~\ref{sec:sce} and \ref{sec:model}.}; $I(\vec{p})$ is invariant under unitary basis rotations. One can also readily check that $I(\vec{p})$, as defined in Eq.~(\ref{eq:I(p)}), is a real and positive quantity (App.~\ref{app:I(p)}), despite the fact that off-diagonal spectral functions aren't positive-definite, and even complex-valued in general. As shown below, there is no general relation between $A^<_{\alpha\beta}$ and $A^<_{\beta\alpha}$ that would make the off-diagonal elements disappear from Eq.~(\ref{eq:I(p)}). Only specific symmetries of the interaction can constrain the off-diagonal spectral functions to vanish. Equation~(\ref{eq:I(p)}) also makes it clear that the photoemission matrix elements will not ``hide'' the off-diagonal terms, unless they hide all but one of the diagonal terms. Therefore, a model for $\Delta_{\vec{p}\alpha}$ that would remove all off-diagonal spectral functions from $I(\vec{q})$ necessarily also removes all but one of the diagonal spectral functions. In the photoemission from crystals, this means that only one of the bands is visible in each Brillouin zone. An example of this mechanism will be provided in Sec.~\ref{sec:matrix-element}. Another consequence is that no assumption about the matrix element can turn Eq.~(\ref{eq:I(p)}) into a weighted sum of all diagonal spectral functions.

Diagonal and off-diagonal self-energies typically have structures at the same characteristic energies \cite{Yam-2025}. Consequently, diagonal and off-diagonal spectral functions also have features at typically the same energies, and those features have similar magnitudes near band crossings. Therefore, the off-diagonal spectral functions give positive or negative contributions mostly near band crossings, affecting the distribution of spectral weight along the quasiparticle branches of the photoemission map. Illustrations will be given in Sec.~\ref{sec:model}.

In the following, we start by reviewing the general properties of spectral functions in Sec.~\ref{sec:A}. Then, as an example of intrinsically multiband self-energy, we describe and discuss the case of the electron-phonon interaction in Sec.~\ref{sec:sce}. In Sec.~\ref{sec:model}, we introduce a minimal one-dimensional two-band model and compute spectral functions in the presence of electron-phonon interaction in order to illustrate the nature of the band-crossing issue. We show how certain assumptions about the electron-phonon coupling lead to unphysical predictions and we propose solutions. Inclusion of the photoemission matrix element allows us to compute ARPES intensities within this model and to show when and how they differ from the spectral functions. Conclusions and perspectives are given in Sec.~\ref{sec:conclusion}.

\section{Properties of off-diagonal spectral functions}
\label{sec:A}

Off-diagonal spectral functions arise, because the interactions induce off-diagonal terms in the single-particle Green's function, even in a basis where the noninteracting Green's function is diagonal. For instance, the Green's function of a crystal is diagonal in the Bloch basis at the mean-field level. The interactions beyond mean field do not in general follow the discrete translational symmetry of the lattice, resulting in off-diagonal self-energies and off-diagonal components in the interacting Green's function. Very much like the diagonal ones, these off-diagonal Green's functions have a Lehmann spectral representation. However, the corresponding spectral functions have markedly different properties compared with the spectral functions of the diagonal terms. Hereafter we contrast the properties of the off-diagonal spectral functions with the familiar properties of diagonal ones. We only discuss the \emph{total} spectral function, which corresponds to the retarded Green's function. Greater and lesser spectral functions and Green's functions are defined and discussed in Appendix~\ref{app:G><R}.

All spectral functions can be expressed using a complete set of many-particle Hamiltonian eigenstates [Eq.~(\ref{eq:A><R})]. One very general property follows directly from these expressions and the anti-commutation of fermions:
\begin{equation}
	\int_{-\infty}^{\infty}dE\,A_{\alpha\beta}(E)=\delta_{\alpha\beta},
\end{equation}
with $\delta_{\alpha\beta}$ the Kronecker symbol. This sum rule implies that off-diagonal spectral functions have alternating signs, as they integrate to zero. For a quantum system in a stationary state, the spectral functions are Hermitian, which may be interpreted as a manifestation of detailed balance:
\begin{equation}\label{eq:AA*}
	A_{\alpha\beta}(E)=[A_{\beta\alpha}(E)]^*\qquad\text{(stationary state)}.
\end{equation}
Together with the definitions in Eqs.~(\ref{eq:A><R}), this shows that the diagonal spectral functions are real and positive. In contrast, the off-diagonal ones are in general complex. They can be related to the complex-valued retarded Green's function via
\begin{equation}\label{eq:A-GR}
	A_{\alpha\beta}(E)=\frac{i}{2\pi}\left\{G^R_{\alpha\beta}(E/\hbar)-
	\left[G^R_{\beta\alpha}(E/\hbar)\right]^*\right\}.
\end{equation}
The familiar relation $A_{\alpha\alpha}(E)=-\frac{1}{\pi}\mathrm{Im}\,G^R_{\alpha\alpha}(E/\hbar)$ for the diagonal terms is a special case of Eq.~(\ref{eq:A-GR}). Finally, for a quantum system in a thermal state, the lesser spectral function appearing in Eq.~(\ref{eq:I(p)}) is related to the total spectral function via (App.~\ref{app:G><R})
\begin{equation}
	A^<_{\alpha\beta}(E)=A_{\alpha\beta}(E)f(E)\qquad\text{(thermal state)},
\end{equation}
where $f(E)$ is the Fermi--Dirac distribution.

Equation~(\ref{eq:AA*}) implies that $\mathrm{Im}\,A_{\alpha\beta}(E)=-\mathrm{Im}\,A_{\beta\alpha}(E)$, such that if the photoemission matrix elements are real, these imaginary contributions cancel by pairs in Eq.~(\ref{eq:I(p)}). The simple rule of thumb for the matrix element is (see Sec.~\ref{sec:matrix-element}) $\Delta_{\vec{p}\alpha}\propto(\vec{\epsilon}\cdot\vec{p})\varphi_{\alpha}(\vec{p})$, where $\vec{\epsilon}$ is the light polarization and $\varphi_{\alpha}(\vec{p})$ the Fourier component of $\varphi_{\alpha}(\vec{r})$ at the photoelectron wavevector. In a time-reversal symmetric bulk crystal, the Fourier components of the periodic part of the Bloch functions can be chosen real, which implies that $\varphi_{\vec{k}n}(\vec{r})=\varphi^*_{\vec{k}n}(-\vec{r})$ and consequently $\varphi_{\vec{k}n}(\vec{p})$ is real. In more realistic models or more general conditions, however, the photoemission matrix elements are complex valued \cite{Yu-1998, Heinzmann-2012, Moser-2017, Schuler-2022}. In general, Eq.~(\ref{eq:I(p)}) can be split as
\begin{multline}\label{eq:I(q)-split}
	I(\vec{p})=\frac{2\pi}{\hbar}\sum_{\alpha}|\Delta_{\vec{p}\alpha}|^2A^<_{\alpha\alpha}(E_{\vec{p}}-h\nu)\\
	+\frac{4\pi}{\hbar}\sum_{\alpha<\beta}\mathrm{Re}\,(\Delta^{}_{\vec{p}\alpha}\Delta^*_{\vec{p}\beta})\,
	\mathrm{Re}\,A^<_{\alpha\beta}(E_{\vec{p}}-h\nu)\\
	-\frac{4\pi}{\hbar}\sum_{\alpha<\beta}\mathrm{Im}\,(\Delta^{}_{\vec{p}\alpha}\Delta^*_{\vec{p}\beta})\,
	\mathrm{Im}\,A^<_{\alpha\beta}(E_{\vec{p}}-h\nu).
\end{multline}
The first line gives the ``trace'' approximation commonly used to calculate photoemission intensities \cite{Bansil-1999, Damascelli-2003, Minar-2011, Moser-2017, Sobota-2021}; the second line is a correction that is especially important near band crossings (Sec.~\ref{sec:model}); the third line contributes whenever the photoemission matrix element isn't real valued (Sec.~\ref{sec:matrix-element}).

\section{Multiband electron-phonon self-energy}
\label{sec:sce}

We discuss the electron-phonon interaction as one example giving a self-energy with interband terms. Other types of interactions with off-diagonal self-energies have been considered before, for instance to describe correlation-enhanced spin-orbit coupling in Sr$_2$RuO$_4$ \cite{Kim-2018, Tamai-2019} or electron-plasmon and electron-magnon scattering in elementary ferromagnetic metals \cite{Nabok-2021}. A phonon breaks the lattice periodicity of a crystal and the exact electron-phonon self-energy therefore does not conserve crystal momentum. When the electron-phonon interaction is treated in the harmonic approximation, however, the interaction potential stems from the gradient of the equilibrium potential, which is lattice-periodic. In this case, the self-energy depends on a single conserved wavevector $\vec{k}$ within the first Brillouin zone. Because phonon exchange between electrons can induce interband transitions, the electron-phonon self-energy $\Sigma_{nn'}(\vec{k},E)$ is in general non-diagonal in the Bloch-band indices.

If the interaction between the phonons is ignored, the retarded self-energy in the self-consistent exchange approximation---also known as self-consistent Born approximation (SCBA)---is given by the expression \cite{Migdal-1958, Engelsberg-1963, Frederiksen-2007}
\begin{multline}\label{eq:Sigma}
	\Sigma_{nn'}(\vec{k},E)=\\\int_{-\infty}^{\infty}dE'\,
	\frac{1}{N}\sum_{\vec{q}\lambda n_1n_2}
	g^{\lambda}_{\vec{k}n\vec{k}+\vec{q}n_1}
	A_{n_1n_2}(\vec{k}+\vec{q},E')
	g^{\lambda}_{\vec{k}+\vec{q}n_2\vec{k}n'}\\
	\times\left[\frac{f(E')+b(\hbar\omega_{\vec{q}\lambda})}
	{E+\hbar\omega_{\vec{q}\lambda}-E'+i0^+}+
	\frac{1-f(E')+b(\hbar\omega_{\vec{q}\lambda})}
	{E-\hbar\omega_{\vec{q}\lambda}-E'+i0^+}\right].
\end{multline}
For completeness and clarity of notation, this formula is derived in Appendix~\ref{app:sce}. A Bloch electron with quantum numbers $(\vec{k}n')$ emits a phonon of frequency $\omega_{\vec{q}\lambda}$ and transitions to the Bloch state $(\vec{k}+\vec{q}n_2)$ with amplitude $g^{\lambda}_{\vec{k}+\vec{q}n_2\vec{k}n'}$. $A_{nn'}$ is the spectral function of the retarded single-particle Green's function $G^R_{nn'}$, which describes the dynamics of Bloch waves coupled to phonons. The matrix $G^R_{nn'}$ is related to the matrix $\Sigma_{nn'}$ by Dyson's equation
\begin{equation}\label{eq:Dyson}
	G^R(\vec{k},E)=\left\{[G_0^R(\vec{k},E)]^{-1}-\Sigma(\vec{k},E)\right\}^{-1},
\end{equation}
with $[G_0^R(\vec{k},E)]_{nn'}=\delta_{nn'}/(E-\varepsilon_{\vec{k}n}+i0^+)$. The last line in Eq.~(\ref{eq:Sigma}) represents the dynamical constraints of the relaxation processes, with $f(E)$ and $b(E)$ the Fermi--Dirac and Bose--Einstein distributions, respectively. Equations~(\ref{eq:Dyson}), (\ref{eq:A-GR}), and (\ref{eq:Sigma}) form together a closed set of equations taking as input the bands $\varepsilon_{\vec{k}n}$, the phonon frequencies $\omega_{\vec{q}\lambda}$, the coupling function $g^{\lambda}_{\vec{k}n\vec{k}'n'}$, as well as the chemical potential $\mu$ and temperature $T$, and delivering $\Sigma_{nn'}(\vec{k},E)$ as output.

In Eq.~(\ref{eq:Sigma}), the first term in the square brackets is only significant for $E\lesssim\mu$, up to thermal effects, and describes the relaxation of holes, while the second term describes the relaxation of electrons with energies $E\gtrsim \mu$. By ``holes'' and ``electrons'', we actually mean many-electron states with one electron less and one electron more (see App.~\ref{app:sce}). The physical interpretation of the second term goes as follows. The many-electron state with one additional electron in the Bloch wave $(\vec{k}n')$ has an excess energy $E$ spread around $\varepsilon_{\vec{k}n'}$, because it is not a Hamiltonian eigenstate. It couples to the lattice with $g^{\lambda}_{\vec{k}+\vec{q}n_2\vec{k}n'}$ and emits a phonon of wavevector $-\vec{q}$ and frequency $\omega_{\vec{q}\lambda}$, while generating amplitudes on all states with one additional electron in the Bloch wave $(\vec{k}+\vec{q}n_2)$, having excess energy around $E'=\varepsilon_{\vec{k}n'}-\hbar\omega_{\vec{q}\lambda}$. This process requires the state at energy $E'$ to be unoccupied [factor $1-f(E')$]. The excess electron relaxes further via all possible scattering channels from band $n_2$ to band $n_1$, as dictated by $A_{n_1n_2}(\vec{k}+\vec{q},E')$. It then couples again to the lattice with $g^{\lambda}_{\vec{k}n\vec{k}+\vec{q}n_1}$ and absorbs the emitted phonon, generating amplitudes on all states with excess electron in the Bloch state $(\vec{k}n)$. The denominator represents the energy conservation $E'=E-\hbar\omega_{\vec{q}\lambda}$. The factor $b(\hbar\omega_{\vec{q}\lambda})$ reveals the phenomenon of stimulated emission, whereby the relaxation rate is enhanced if the phonon is already thermally activated. The fact that the phonon quantum numbers $\vec{q}$ and $\lambda$ are conserved during the process results from the assumption of noninteracting phonons.

One notices two kinds of intraband scattering processes. Those that are genuinely intraband correspond to $n=n_1=n_2=n'$. Those that involve ``excursions'' in the other bands correspond to $n=n'$ and require at least one of $n_1$ and $n_2$ to be different from $n$. On the other hand, interband processes with $n\neq n'$ occur whenever $g_{nn'}$ and/or $A_{nn'}$ is nondiagonal.

\section{Band-crossing ambiguity in a simple model}
\label{sec:model}

\subsection{Definition of the model}

\begin{figure}[tb]
\includegraphics[width=\columnwidth]{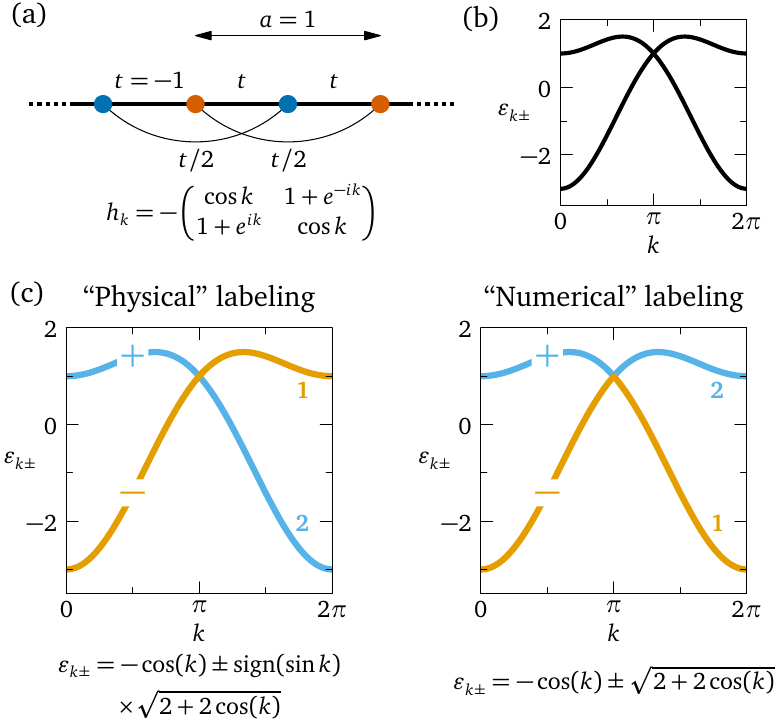}
\caption{\label{fig:model}
(a) One-dimensional tight-binding chain with two orbitals per cell, corresponding to the indicated Bloch Hamiltonian, and (b) corresponding band structure. (c) Comparison of the physical and numerical band labelings. The corresponding expressions for the eigenvalues $\varepsilon_{k\pm}$ are indicated below the panels.
}
\end{figure}

In order to illustrate the nature of the band-crossing issue without inessential numerical complexity, we will work here with a one-dimensional tight-binding model. Consider the chain depicted in Fig.~\ref{fig:model}(a), with band structure as plotted in Fig.~\ref{fig:model}(b). The two bands may be labeled in several different ways, two of which are represented in Fig.~\ref{fig:model}(c). The functions giving the eigenvalues $\varepsilon_{k\pm}$ must be $2\pi$-periodic. Clearly, no labeling scheme can give $2\pi$-periodic functions that are both continuous and differentiable. The labeling denoted ``physical'' in Fig.~\ref{fig:model}(c) is differentiable at the crossing but discontinuous at the zone boundary, while the labeling denoted ``numerical''---which is the default one used by most numerical diagonalization routines---is continuous at the zone boundaries but not differentiable at the crossing. Note that the continuous \emph{and} differentiable expression $-\cos(k)\pm2\cos(k/2)$ indeed reproduces the bands, but it is $4\pi$- rather than $2\pi$-periodic.

For two bands, the inversion in Eq.~(\ref{eq:Dyson}) is straightforward. Lightening the notation for a while, we have
\begin{multline}\label{eq:2band}
	\begin{pmatrix}E-\varepsilon_1-\Sigma_{11} & -\Sigma_{12} \\
	-\Sigma_{21} & E-\varepsilon_2-\Sigma_{22}\end{pmatrix}^{-1}\\
	=\begin{pmatrix}
	\frac{1}{E-\varepsilon_1-\left[\Sigma_{11}
	+\frac{\Sigma_{12}\Sigma_{21}}{E-\varepsilon_2-\Sigma_{22}}\right]} & 
	\frac{\frac{\Sigma_{12}}{E-\varepsilon_2-\Sigma_{22}}}
	{E-\varepsilon_1-\left[\Sigma_{11}
	+\frac{\Sigma_{12}\Sigma_{21}}{E-\varepsilon_2-\Sigma_{22}}\right]} \\
	\frac{\frac{\Sigma_{21}}{E-\varepsilon_1-\Sigma_{11}}}
	{E-\varepsilon_2-\left[\Sigma_{22}
	+\frac{\Sigma_{21}\Sigma_{12}}{E-\varepsilon_1-\Sigma_{11}}\right]} &
	\frac{1}{E-\varepsilon_2-\left[\Sigma_{22}
	+\frac{\Sigma_{21}\Sigma_{12}}{E-\varepsilon_1-\Sigma_{11}}\right]}
	\end{pmatrix}.
\end{multline}
It is seen that the diagonal components $G_{11}$ and $G_{22}$ carry effective self-energies
\begin{equation*}
	\Sigma_1=\Sigma_{11}
	+\frac{\Sigma_{12}\Sigma_{21}}{E-\varepsilon_2-\Sigma_{22}},\quad
	\Sigma_2=\Sigma_{22}
	+\frac{\Sigma_{21}\Sigma_{12}}{E-\varepsilon_1-\Sigma_{11}},
\end{equation*}
that account for direct intraband scattering as well as higher-order intraband processes involving an ``excursion'' through the other band, e.g., scattering from band 1 to band 2 with $\Sigma_{12}$, propagation in band 2 with $1/(E-\varepsilon_2-\Sigma_{22})$, and scattering back to band 1 with $\Sigma_{21}$. The true interband processes, in which for instance an electron extracted from band 1 leaves a hole in band 2, are accounted for by the off-diagonal elements $G_{12}$ and $G_{21}$. One sees that $G_{12}=G_{11}\frac{\Sigma_{12}}{E-\varepsilon_2-\Sigma_{22}}$, meaning that the hole created in band 1 propagates in band 1, before being scattered to band 2, propagating in band 2, and finally recombining.

To make the model as simple as possible while keeping its physical consistency, we now adopt three simplifications to the self-energy Eq.~(\ref{eq:Sigma}). We specialize to a single dispersionless phonon: $\omega_{\vec{q}\lambda}\to\omega_0$. We furthermore assume that $k_{\mathrm{B}}T\ll\hbar\omega_0$, meaning that $b(\hbar\omega_0)$ is exponentially small and we neglect it. Finally, we consider a band insulator with all bands of interest fully occupied, such that $f(E')=1$ for all relevant energies $E'$, that are constrained by the spectral functions to be concentrated around $\varepsilon_{\vec{k}+\vec{q}n}$. This leads to the following simpler model, which is sufficient for our purposes:
\begin{multline}\label{eq:Sigma0}
	\Sigma_{nn'}(\vec{k},E)=\frac{1}{N}\sum_{\vec{q} n_1n_2}
	g_{\vec{k}n\vec{k}+\vec{q}n_1}g_{\vec{k}+\vec{q}n_2\vec{k}n'}\\
	\times \int_{-\infty}^{\infty}dE'\,
	\frac{A_{n_1n_2}(\vec{k}+\vec{q},E')}{E+\hbar\omega_0-E'+i0^+}.
\end{multline}
In a recent work we used a first-order (non self-consistent) one-band version of this expression to analyze photoemission data of transition-metal dichalcogenides monolayers deposited on hexagonal Boron nitride, where $g_{\vec{k}n\vec{k}+\vec{q}n}$ was computed from the Coulomb interaction with the phonons of the polar substrate \cite{Gatti-2026}. The first-order approximation amounts to replacing $A_{nn'}(\vec{k},E)$ by $A^{(0)}_{nn'}(\vec{k},E)=\delta_{nn'}\delta(E-\varepsilon_{\vec{k}n})$, which is the spectral function of $[G_0^R(\vec{k},E)]_{nn'}$. When using Eq.~(\ref{eq:Sigma0}) in what follows, we will cancel a renormalization of the band crossing energy by subtracting the value of $\mathrm{Re}\,\Sigma_{11}$ evaluated at the crossing from the diagonal elements $\Sigma_{nn}(\vec{k},E)$.

\subsection{Example of an inconsistent assumption for the self-energy, leading to unphysical predictions}

\begin{figure}[b]
\includegraphics[width=\columnwidth]{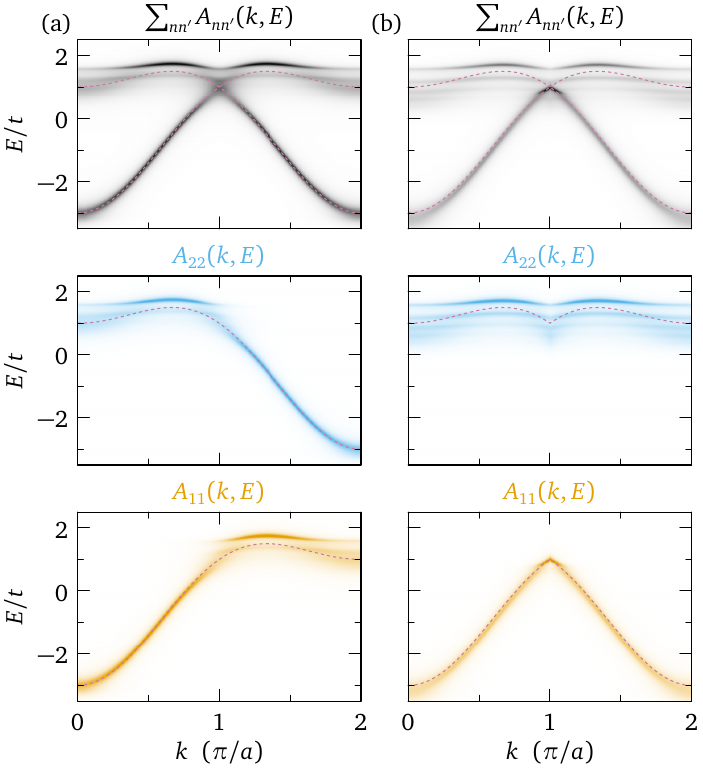}
\caption{\label{fig:gdeltannp}
Inconsistent model with band-diagonal self-energy. Individual spectral functions (bottom panels) and sum of all spectral functions (top panels) using (a) the physical and (b) the numerical band-labeling scheme, assuming that the electron-phonon coupling function is band-diagonal in both cases. The labeling-dependent observable result reveals an inconsistent modeling. The dotted lines show the noninteracting bands.
}
\end{figure}

In a search for simplicity, one may want to assume that the electron-phonon coupling function is band-diagonal: $g_{\vec{k}n\vec{k}'n'}\propto\delta_{nn'}$. This assumption implies that the self-energy is band-diagonal as well. This is obvious at first order---since $A^{(0)}_{nn'}$ is band-diagonal---and continues to hold at subsequent iterations, because the Green's function remains diagonal [see Eq.~(\ref{eq:2band})]. Hence this model is necessarily unphysical near a band crossing, because for a given physical system the self-energy cannot be diagonal with all band-numbering conventions. In other words, the assumption $g_{\vec{k}n\vec{k}'n'}\propto\delta_{nn'}$ represents microscopic constraints about the system that are \emph{different} in the various possible band labelings. As a result, the observable properties like $I(\vec{p})$ depend on the band labeling.

This is illustrated in Fig.~\ref{fig:gdeltannp}, using the simplest model of this kind, $g_{\vec{k}n\vec{k}'n'}=g_0\delta_{nn'}$. We insert this in Eq.~(\ref{eq:Sigma0}), the resulting self-consistent self-energies in Eq.~(\ref{eq:2band}), and we finally compute the spectral functions using Eq.~(\ref{eq:A-GR}). The parameters are $g_0=0.4t$, $\hbar\omega_0=0.2t$, and the spectral features are broadened with the replacement $0^+\to0.05t$. One sees that the individual spectral functions depend on the band labeling, which is expected. However, their sum also depends on the labeling, underlining the fact that the two calculations actually correspond to different microscopic models.

\subsection{Consistent model with band-independent self-energy}

A pragmatic solution is to relax the band-diagonal constraint and take instead $g_{\vec{k}n\vec{k}'n'}$ independent of $n$ and $n'$. In this case, the self-energy itself is independent of $n$ and $n'$, having identical intra- and interband components. The self-energy is therefore independent of the band-labeling scheme. The spectral functions still depend on the labeling as they should, but the observable properties do not.

\begin{figure}[tb]
\includegraphics[width=\columnwidth]{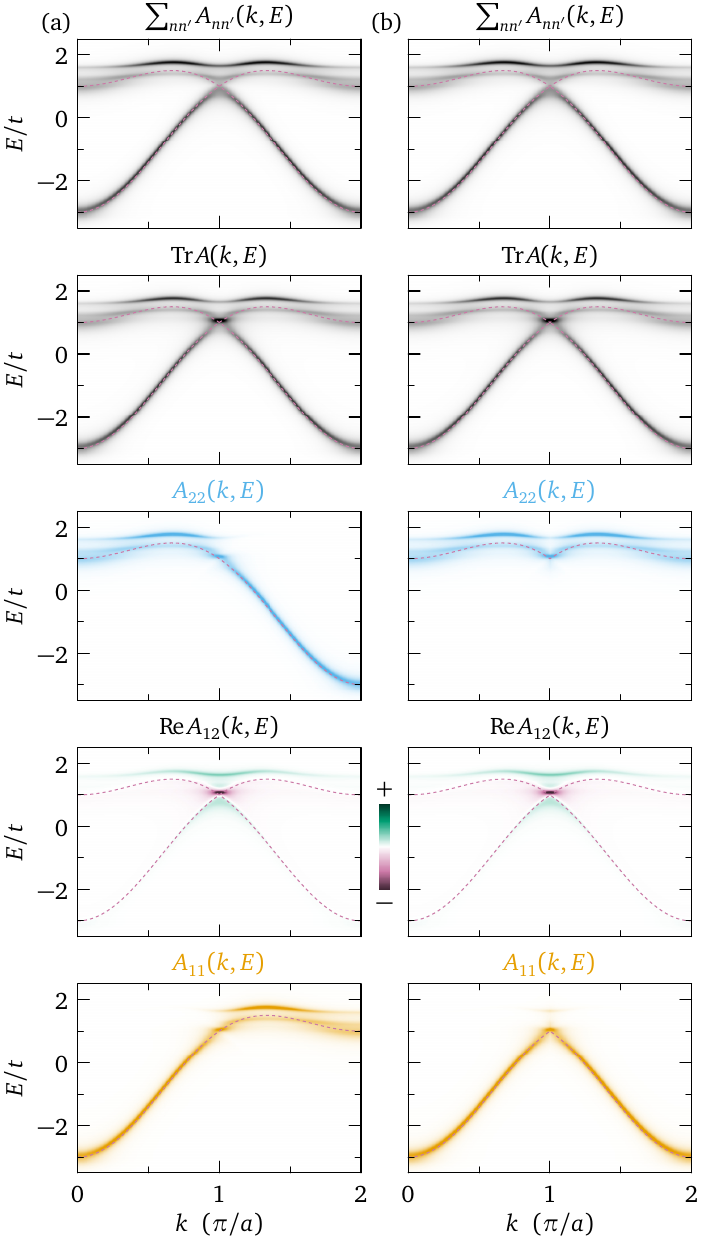}
\caption{\label{fig:gfull}
Consistent model with band-independent self-energy.
Individual spectral functions (bottom panels) and sum of all or only diagonal spectral functions (top panels) using (a) the physical and (b) the numerical band labeling scheme, assuming that the electron-phonon coupling function is independent of the band index. Both labelings give the same observable properties. The dotted lines show the noninteracting bands.
}
\end{figure}

With a band-independent self-energy, Eqs.~(\ref{eq:2band}) and (\ref{eq:A-GR}) imply that $\mathrm{Im}\,A_{12}=\mathrm{Im}\,A_{21}=0$. In Fig.~\ref{fig:gfull}, we display $A_{11}$, $\mathrm{Re}\,A_{12}$ and $A_{22}$ for the physical and numerical labelings with the parameters $g_{\vec{k}n\vec{k}'n'}=0.25t$ and $\hbar\omega_0=0.2t$. The off-diagonal spectral function is negative at the band crossing, resulting in the near complete suppression of spectral weight in $\sum_{nn'}A_{nn'}$ at the crossing. We also display $\mathrm{Tr}\,A=A_{11}+A_{22}$ for comparison. It is seen that the diagonal and off-diagonal spectral functions have similar magnitudes and that the weight removed at the crossing by $A_{12}$ is pushed to the upper and lower quasiparticle bands, leading to a more uniform distribution of weight along these bands in $\sum_{nn'}A_{nn'}$, as compared to $\mathrm{Tr}\,A$. Note that all grayscale panels in Fig.~\ref{fig:gfull} share the same colorscale. 

Although the model with a single band-independent self-energy may prove convenient as a first step to model photoemission data, it does not allow one to extract band-dependent scattering information. Its merit is nevertheless to enable a physically consistent parametrization of the data. However, being severely constrained, this model may not have enough freedom to correctly capture the interaction-induced hybridization at the band crossing.

\subsection{Consistent model with band-dependent self-energy}

\begin{figure}[b]
\includegraphics[width=0.9\columnwidth]{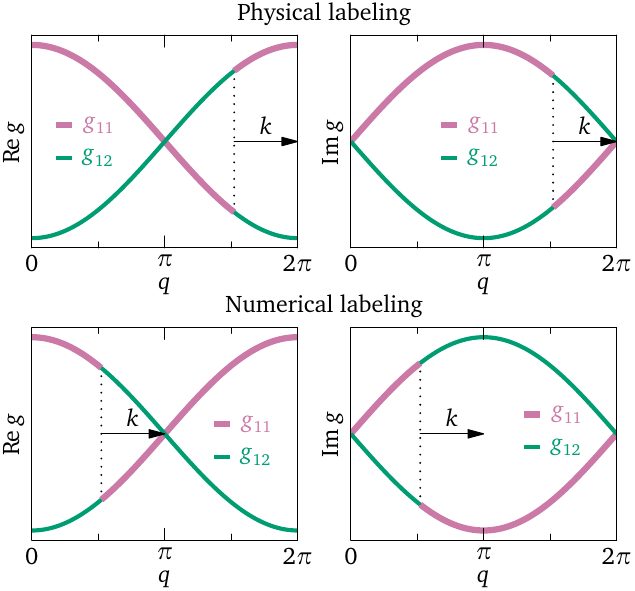}
\caption{\label{fig:guu}
Dependence of $g_{knk+qn'}$ on $q$, as given by Eqs.~(\ref{eq:guu}) and (\ref{eq:u}) for $V_{\nu}^{\vec{q}\lambda}=1$ and $k=1.5\pi$. The left and right panels show the real and imaginary parts, respectively.
}
\end{figure}

\begin{figure}[tb]
\includegraphics[width=\columnwidth]{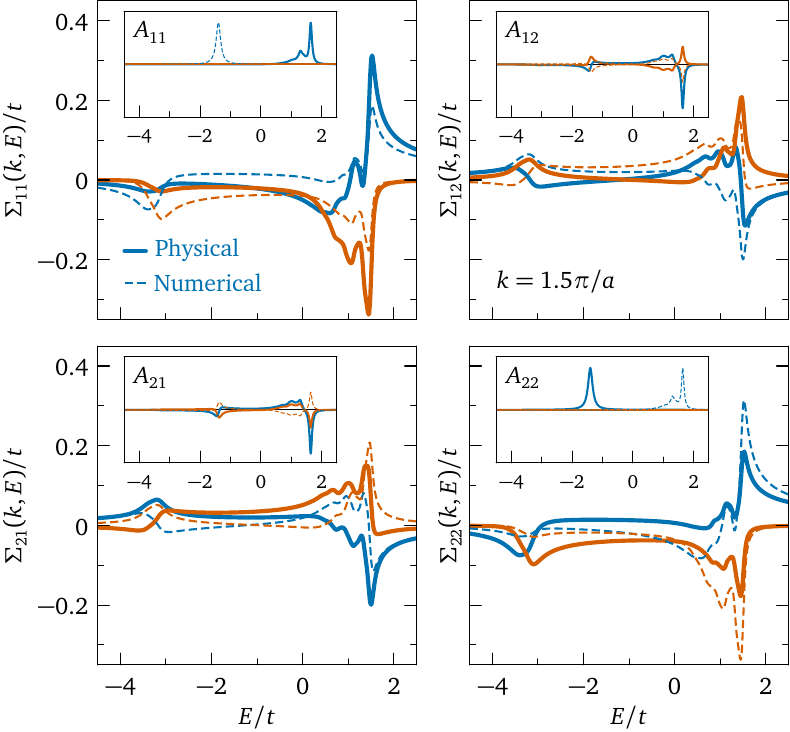}
\caption{\label{fig:sigma}
Self-energy matrix (main panels) and spectral function matrix (insets) versus $E$ for $k=1.5\pi/a$. The real parts are colored in blue and the imaginary parts in orange. Solid and dashed lines correspond to the physical and numerical labelings, respectively.
}
\end{figure}

In this section, we construct a phenomenological tight-binding model for $g^{\lambda}_{\vec{k}n\vec{k}'n'}$ that can give band-dependent self-energies, but is nevertheless immune to the band-labeling arbitrariness. For this purpose, we start from the potential of the phonon, which does not depend on the bands. Let $\Delta V^{\vec{q}\lambda}$ be the potential induced by the phonon of frequency $\omega_{\vec{q}\lambda}$. In the local (orbital) basis that we denote $|\vec{R}\nu\rangle$, where $\vec{R}$ is a Bravais-lattice vector and $\nu$ enumerates the degrees of freedom in the unit cell, this potential is dominated by diagonal matrix elements. The electron-phonon coupling in Eq.~(\ref{eq:Sigma}) is the matrix element of $\Delta V^{\vec{q}\lambda}$ in the basis of Bloch waves \cite{Giustino-2017}. If we retain only diagonal matrix elements in the local basis, this gives:
\begin{multline}\label{eq:gknkpnp}
	g^{\lambda}_{\vec{k}n\vec{k}'n'}=
	\langle\vec{k}n|\Delta V^{\vec{q}\lambda}|\vec{k}'n'\rangle\\
	=\sum_{\vec{R}\nu}\langle\vec{k}n|\vec{R}\nu\rangle
	\langle\vec{R}\nu|\Delta V^{\vec{q}\lambda}|\vec{R}\nu\rangle
	\langle\vec{R}\nu|\vec{k}'n'\rangle.
\end{multline}
To describe a modulation of wavevector $\vec{q}$ with different amplitudes on each degree of freedom in the unit cell, we use $\langle\vec{R}\nu|\Delta V^{\vec{q}\lambda}|\vec{R}\nu\rangle\sim 2V_{\nu}^{\vec{q}\lambda}\cos(\vec{q}\cdot\vec{R})$. The Bloch wave has the form $\langle\vec{R}\nu|\vec{k}n\rangle=\frac{1}{\sqrt{N}}u_{\vec{k}n\nu}e^{i\vec{k}\cdot\vec{R}}$, where $u_{\vec{k}n\nu}$ are the components of the eigenvector corresponding to the eigenvalue $\varepsilon_{\vec{k}n}$. Inserting these elements, we obtain
\begin{equation}\label{eq:guu}
	g^{\lambda}_{\vec{k}n\vec{k}'n'}=
	\sum_{\nu}V_{\nu}^{\vec{q}\lambda}u^*_{\vec{k}n\nu}
	\left(\delta_{\vec{k}'\vec{k}-\vec{q}}
	+\delta_{\vec{k}'\vec{k}+\vec{q}}\right)u_{\vec{k}'n'\nu}.
\end{equation}
It follows that the product appearing in Eq.~(\ref{eq:Sigma}) is
\begin{equation*}
	g^{\lambda}_{\vec{k}n\vec{k}+\vec{q}n_1}
	g^{\lambda}_{\vec{k}+\vec{q}n_2\vec{k}n'}
	=\sum_{\mu\nu}V_{\mu}^{\vec{q}\lambda}V_{\nu}^{\vec{q}\lambda}
	u^*_{\vec{k}n\mu}u^{}_{\vec{k}n'\nu}
	u^*_{\vec{k}+\vec{q}n_2\nu}u^{}_{\vec{k}+\vec{q}n_1\mu}.
\end{equation*}
Like the bands, the eigenvectors depend on the labeling scheme. For the one-dimensional model considered in this section, the eigenvectors can be chosen as \footnote{The arbitrary phase of the wavevectors in Eq.~(\ref{eq:u}) implies that the off-diagonal self-energies in Eqs.~(\ref{eq:Sigma0}) and (\ref{eq:Sigma}), the off-diagonal Green's functions in Eq.~(\ref{eq:2band}), and the off-diagonal spectral functions in Eq.~(\ref{eq:A-GR}) all depend explicitly on this phase choice. The phase also affects the matrix elements in Eq.~(\ref{eq:I(p)}), such that the photocurrent is independent of the arbitrary phases. Here, we fix the phases by making the first component of the eigenvectors real.}
\begin{equation}\label{eq:u}
	u_{k\pm}=\begin{cases}
	\frac{1}{\sqrt{2}}\left(1,~\mp\mathrm{sign}(\sin k)
	\frac{\sqrt{2+2\cos k}}{1+e^{-ik}}\right) & \text{\footnotesize Physical labeling}\\[1em]
	\frac{1}{\sqrt{2}}\left(1,~\mp
	\frac{\sqrt{2+2\cos k}}{1+e^{-ik}}\right) & \text{\footnotesize Numerical labeling}.
	\end{cases}
\end{equation}
When the labeling of the band changes, the concomitant change in the eigenvectors ensures that diagonal terms in the coupling function become off-diagonal and conversely. Within our two-band model, Eq.~(\ref{eq:guu}) gives $g_{11}=g_{22}$ and $g_{12}=g_{21}$. Figure~\ref{fig:guu} shows that, with the physical labeling that is singular at the zone boundary, the coupling functions plotted as a function of $q$ switch at $q=2\pi/a-k$, i.e., when $k+q$ reaches the zone boundary. With the numerical labeling that is singular at $\pi/a$, they switch at $q=\pi/a-k$.

In Fig.~\ref{fig:sigma}, we display the self-energy matrix resulting from $q$-independent amplitudes $(V^{q\lambda}_1,V^{q\lambda}_2)=(0.2,0.4)t$, with a phonon energy $\hbar\omega_0=0.2t$. The self-energies depend weakly on $k$ due to the $q$-dependence of the coupling (Fig.~\ref{fig:guu}). They are displayed at the point $k=1.5\pi/a$. The main structures occur near the van Hove singularities at $E/t=-3,1,1.5$ and are dressed by multi-phonon features. The diagonal self-energies are different and they get exchanged upon changing the labeling from physical to numerical, because the bands at $k=1.5\pi/a$ get exchanged (see Fig.~\ref{fig:model}). Both $\Sigma_{11}$ and $\Sigma_{22}$ have negative imaginary parts, ensuring positivity of $A_{11}$ and $A_{22}$. The off-diagonal self-energies are also different and they swap with changing the labeling. Their imaginary parts can be positive or negative, resulting in complex-valued off-diagonal spectral functions. Note that $\Sigma_{12}$ and $\Sigma_{21}$ are not related in any obvious way \footnote{Consistently with the general principles, Eqs.~(\ref{eq:Sigma0}) and (\ref{eq:guu}) imply that $\Sigma_{21}^R(k,E)=[\Sigma_{12}^A(k,E)]^*$, where the superscripts $R$ and $A$ refer to retarded and advanced self-energies, respectively. In general, an advanced function cannot be deduced from the corresponding retarded one.}, which implies that the off-diagonal Green's functions in Eq.~(\ref{eq:2band}) are also unrelated. The property $A^{}_{21}=A_{12}^*$ nevertheless holds (insets), as it is enforced by the definition, Eq.~(\ref{eq:A-GR}).

\begin{figure}[tb]
\includegraphics[width=\columnwidth]{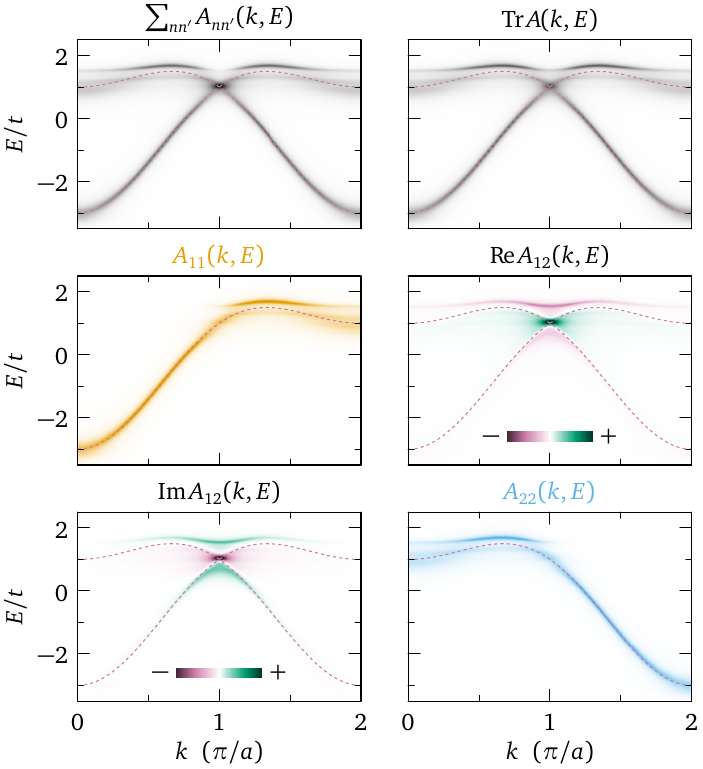}
\caption{\label{fig:case1}
Consistent model with band-dependent self-energy. Diagonal and off-diagonal spectral functions (bottom panels) and sum of all or only diagonal spectral functions (top panels) using the physical labeling scheme.
}
\end{figure}

The corresponding spectral functions are displayed in Fig.~\ref{fig:case1}. The physical labeling was used and we checked that the numerical labeling yields identical observable properties. This simulation presents a spectral-weight transfer opposite to the one seen in Fig.~\ref{fig:gfull}: the off-diagonal spectral function reinforces the intensity at the crossing by removing spectral weight from the quasiparticle bands. It turns out that the sign of the real part of the off-diagonal spectral function at the band crossing is the sign of $|V^{q\lambda}_2|-|V^{q\lambda}_1|$. Hence, with two parameters to represent the electron-phonon coupling, this model has enough freedom to capture either constructive or destructive ``interference'' at the band crossing. The real part of $A_{12}$ vanishes identically if $|V^{q\lambda}_1|=|V^{q\lambda}_2|$ (although $\mathrm{Im}\,A_{12}$ doesn't), such that $\sum_{nn'}A_{nn'}=\mathrm{Tr}\,A$ in that case.

\begin{figure}[tb]
\includegraphics[width=\columnwidth]{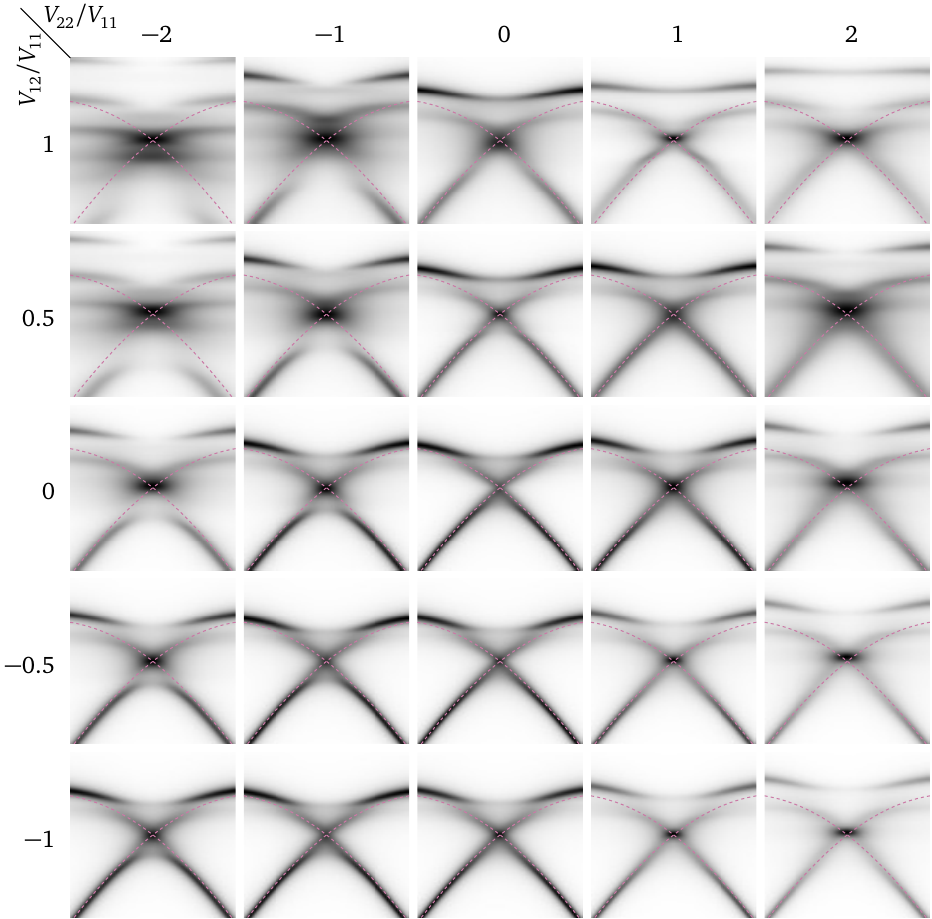}
\caption{\label{fig:case2}
Evolution of the hybridization at the band crossing induced by the electron-phonon interaction, upon varying the matrix elements representing the potential of the phonon, while keeping the coupling constant at the crossing fixed to $\lambda_c=0.2$. Each panel displays $\sum_{nn'}A_{nn'}(k,E)$ over the $k$ range $[0.75, 1.25]\pi/a$ and the $E/t$ range $[0,2]$.
}
\end{figure}

The model is readily extended by relaxing the assumption of a diagonal electron-phonon coupling in the local basis. With intra-unit cell off-diagonal terms $V^{\vec{q}\lambda}_{\mu\nu}=[V^{\vec{q}\lambda}_{\nu\mu}]^*$, Eq.~(\ref{eq:guu}) is replaced by
\begin{equation}
	g^{\lambda}_{\vec{k}n\vec{k}'n'}=
	\sum_{\mu\nu}V_{\mu\nu}^{\vec{q}\lambda}u^*_{\vec{k}n\mu}
	\left(\delta_{\vec{k}'\vec{k}-\vec{q}}
	+\delta_{\vec{k}'\vec{k}+\vec{q}}\right)u_{\vec{k}'n'\nu}.
\end{equation}
In Fig.~\ref{fig:case2}, we show that varying the matrix elements of the phonon potential yields a rich variety of hybridization behaviors. Here we take momentum-independent matrix elements and we vary $V_{22}$ and $V_{12}$ relative to $V_{11}$. In each case, $V_{11}$ is adjusted such that the coupling constant at the crossing is $\lambda_c=0.2$ [see Eq.~(\ref{eq:lambdac}) in App.~\ref{app:sce}]. Note that these matrix elements correspond to the \emph{local} basis. In the band basis, the matrix elements of the phonon potential are just $g^{\lambda}_{\vec{k}n\vec{k}'n'}$---see Eq.~(\ref{eq:gknkpnp})---so the non-vanishing matrix elements are
\begin{equation*}
	\langle\vec{k}n|\Delta V^{\vec{q}\lambda}|\vec{k}\pm\vec{q}n'\rangle=\sum_{\mu\nu}
	V_{\mu\nu}^{\vec{q}\lambda}u^*_{\vec{k}n\mu}u^{}_{\vec{k}\pm\vec{q}n'\nu}.
\end{equation*}
Therefore, considering Eq.~(\ref{eq:u}), the case $V_{22}=V_{12}=0$ in Fig.~\ref{fig:case2} corresponds in the band basis to a band-independent matrix element $V_{11}/2$. This leads to a (pseudo)gap opening with spectral weight removed at the crossing, consistently with the result obtained in Fig.~\ref{fig:gfull} for a band-independent self-energy---with a stronger coupling strength $\lambda_c\sim0.85$. The matrix elements can cooperate to enhance the spectral weight at the crossing as in the case $(V_{22},V_{12})/V_{11}=(1,-1)$, or to mask the hybridization gap as in the case $(V_{22},V_{12})/V_{11}=(-1,-1)$. Interestingly, a large difference between the diagonal matrix elements tends to reinforce the multi-phonon features. Regarding the degree of hybridization and the amount of weight left at the crossing and along the nearly flat emerging quasiparticle band, they depend significantly on the matrix elements of the phonon potential, but without a clear systematics in Fig.~\ref{fig:case2}.

\subsection{Case of strong forward scattering with sidebands}

So far, we have only considered $\vec{q}$-independent matrix elements for the phonon potential. This choice leads to coupling functions that depend only weakly on $\vec{q}$ and to electron-phonon signatures characterized mostly by ``kinks'' in the spectral functions. Now we switch to the regime of strong forward scattering by the phonons, which results in the coupling function being enhanced at $\vec{q}=0$ and leads to electron-phonon signatures in the form of sidebands in the spectral functions \cite{Rademaker-2016, Wang-2016, Gatti-2026}. To model forward scattering using a single dimensionless parameter $f$, we use the following lattice-periodic expression for the matrix elements:
\begin{equation}\label{eq:f}
	V_{\mu\nu}^{\vec{q}}=V_{\mu\nu}e^{-\left[2f\sin(q/2)\right]^2}.
\end{equation}
With the parameters $V_{\mu\nu}$ held fixed, a change of $f$ changes the overall coupling strength. We therefore work at constant $\lambda_c$ when comparing spectra with different values of $f$.

\begin{figure}[tb]
\includegraphics[width=\columnwidth]{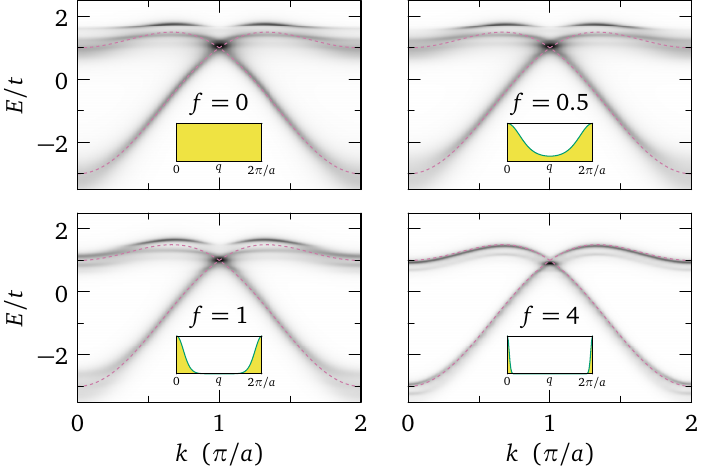}
\caption{\label{fig:case3}
Transition from the kink regime to the sideband regime. The main panels show $\sum_{nn'}A_{nn'}(k,E)$ for $\hbar\omega_0=0.2t$ and the matrix elements given by Eq.~(\ref{eq:f}) with $V_{22}=2V_{11}$, $V_{12}=V_{11}/2$, the indicated value of $f$, and $V_{11}$ fixed such that $\lambda_c=0.15$. The insets show the $q$ dependence of the coupling function $\sim e^{-2\left[2f\sin(qa/2)\right]^2}$.
}
\end{figure}

\begin{figure}[tb]
\includegraphics[width=\columnwidth]{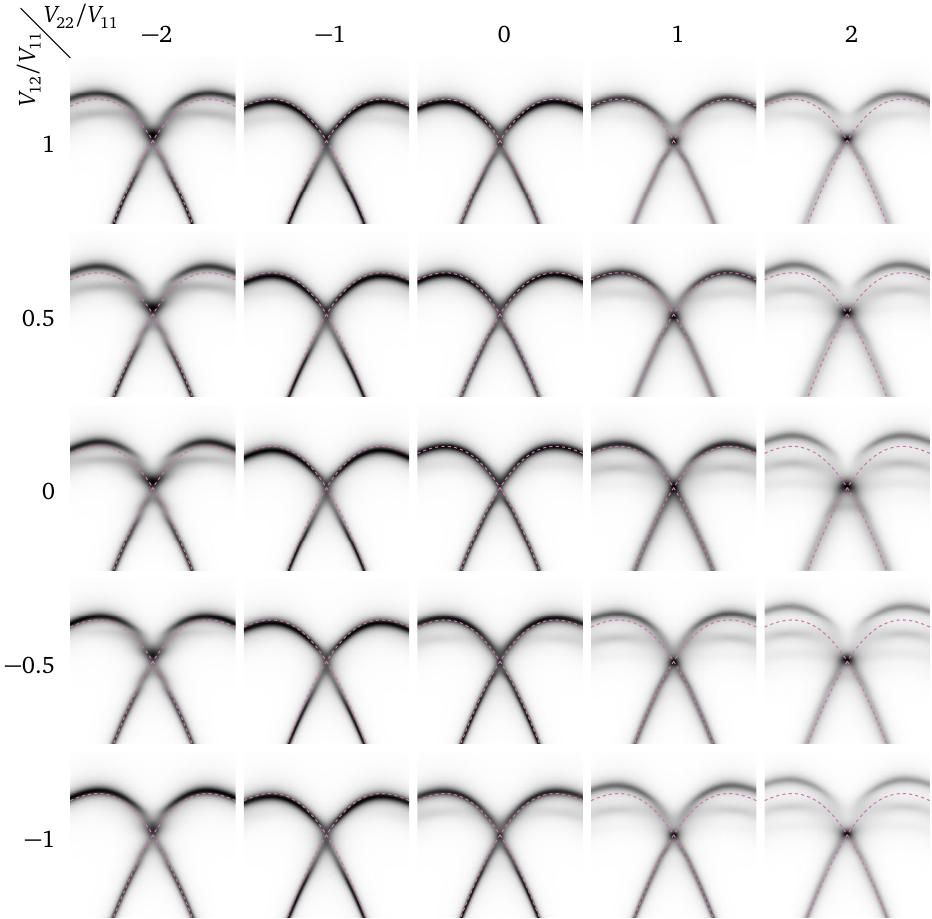}
\caption{\label{fig:case4}
Evolution of the hybridization at the band crossing induced by the electron-phonon interaction, upon varying the matrix elements representing the potential of the phonon as defined in Eq.~(\ref{eq:f}) with $f=2$, while keeping the coupling constant at the crossing fixed to $\lambda_c=0.15$. Each panel displays $\sum_{nn'}A_{nn'}(k,E)$ over the $k$ range $[0.5, 1.5]\pi/a$ and the $E/t$ range $[0,2]$.
}
\end{figure}

In Fig.~\ref{fig:case3}, we show the evolution from the kink regime ($f=0$), where the matrix elements are independent of $q$, to the sideband regime ($f\gtrsim 1$), where the electron-phonon coupling function is peaked at $q=0$ and symmetry-equivalent points. As $f$ increases, the various quasiparticle branches around the bare-band crossing transform into a pair of main bands with the same dispersion as the bare bands, and a pair of sidebands, displaced by the energy of the phonon. At the same time, the lower quasiparticle branch at $k=0$ develops into another sideband. Again, a variety of hybridization behaviors arises when varying the parameters of the phonon potential, as illustrated in Fig.~\ref{fig:case4}. Here also, a large difference between the diagonal matrix element enhances the multi-phonon features. In the cases where $V_{22}=-V_{11}$, the hybridization pseudogap is nearly filled irrespective of the value of $V_{12}$, and would therefore be easily masked in a finite-resolution measurement.

\subsection{Role of the photoemission matrix element}
\label{sec:matrix-element}
 
The sum $\sum_{\alpha\beta}A_{\alpha\beta}(E)$ of all components of the spectral function only corresponds to the photoemission intensity if the matrix elements $\Delta_{\vec{p}\alpha}$ are structureless, i.e., without dependence on $\vec{p}$ \emph{and} $\alpha$. However, physically consistent predictions require one to compute the matrix elements using some final state $|\vec{p}\rangle$ and the \emph{same} basis $|\alpha\rangle$ in which the spectral functions are being evaluated. In this section, we review elementary notions about the matrix elements \cite{Yu-1998, Heinzmann-2012, Moser-2017, Schuler-2022}, compute them for the one-dimensional model used until now, and show that inclusion of the matrix elements in this model leads to predictions for the intensity $I(\vec{q})$ that differ qualitatively from $\sum_{\alpha\beta}A_{\alpha\beta}(E)$.

Within the standard approximation of long-wavelength photons polarized along the unit vector $\vec{\epsilon}$, the light-matter coupling is proportional to $\vec{\epsilon}\cdot\vec{\nabla}$ and the matrix element follows as
\begin{equation}\label{eq:ME}
	\Delta_{\vec{p}\alpha}\simeq\langle\vec{p}|\vec{\epsilon}\cdot\vec{\nabla}|\alpha\rangle
	=-\int d\vec{r}\,\varphi_{\alpha}(\vec{r})\,\vec{\epsilon}\cdot\vec{\nabla}\varphi^*_{\vec{p}}(\vec{r}).
\end{equation}
We used an integration by parts to have the gradient operator acting on the final rather than initial state. If the final state is replaced by a plane wave, $\varphi_{\vec{p}}(\vec{r})\propto e^{i\vec{p}\cdot\vec{r}}$, the resulting matrix element picks the Fourier component of the initial state at the wavevector of the photoelectron:
\begin{equation}
	\Delta_{\vec{p}\alpha}\simeq(\vec{\epsilon}\cdot\vec{p})\varphi_{\alpha}(\vec{p}).
\end{equation}
Note that, within this simple model, $I(\vec{q})\sim|\vec{\epsilon}\cdot\vec{p}|^2$ shows a polarization-dependent intensity, but no dichroism. With circularly-polarized light $\vec{\epsilon}_{\pm}=(\vec{e}_1\pm i\vec{e}_2)/\sqrt{2}$, for instance, $|\vec{\epsilon}_{\pm}\cdot\vec{p}|^2=(\vec{e}_1\cdot\vec{p})^2+(\vec{e}_2\cdot\vec{p})^2$ is independent of the helicity.

When considering tight-binding models on discrete lattices, the state index $\alpha$ is replaced by a Bloch index $(\vec{k}n)$ and the real-space integral in Eq.~(\ref{eq:ME}) is replaced by a sum over the discrete degrees of freedom in the local basis:
\begin{equation}\label{eq:ME-tb0}
	\Delta_{\vec{p}\vec{k}n}\simeq-\sum_{\vec{R}\nu}\varphi_{\vec{k}n}(\vec{R}\nu)\,
	\vec{\epsilon}\cdot\vec{\nabla}_{\vec{R}}\varphi^*_{\vec{p}}(\vec{R}\nu).
\end{equation}
The Bloch states are $\varphi_{\vec{k}n}(\vec{R}\nu)=\frac{1}{\sqrt{N}}u_{\vec{k}n\nu}e^{i\vec{k}\cdot{\vec{R}}}$ and for the final state we take a plane wave $\varphi_{\vec{p}}(\vec{R}\nu)\propto e^{i[\vec{p}\cdot(\vec{R}+\vec{\tau}_{\nu})+\delta_{\nu}]}$. The vectors $\vec{\tau}_{\nu}$ give the positions of the various orbitals in the unit cell and the phase shifts $\delta_{\nu}$ are introduced as knobs to tune the final state away from a pure plane wave. Introduction of these expressions in Eq.~(\ref{eq:ME-tb0}) yields the matrix elements 
\begin{equation}\label{eq:ME-tb}\begin{aligned}
	\Delta_{\vec{p}\vec{k}n}&\simeq
	\delta_{\vec{k}\check{\vec{p}}}(\vec{\epsilon}\cdot\vec{p})M_{\vec{p}n}\\[0.5em]
	M_{\vec{p}n}&=\sum_{\nu}u_{\check{\vec{p}}n\nu}\,e^{-i(\vec{p}\cdot\vec{\tau}_{\nu}+\delta_{\nu})},
\end{aligned}\end{equation}
where $\check{\vec{p}}$ denotes the wavevector corresponding to $\vec{p}$ within the first Brillouin zone. The coherent mixing of orbital components in the matrix element for a given band illustrates the ``orbital interference'' effect \cite{Rostami-2019, Beaulieu-2020, Yen-2024}. The full momentum conservation in Eq.~(\ref{eq:ME-tb}) results from our use of full-space wave functions, rather than the half-space ones that would be required for a better modeling of the photoemission process. In that case, the momentum component normal to the surface isn't conserved. The presence of the eigenvectors $u_{\check{\vec{p}}n\nu}$ makes the matrix elements depend on the band labeling, while ensuring that $I(\vec{q})$ does not.

\begin{figure}[tb]
\includegraphics[width=0.9\columnwidth]{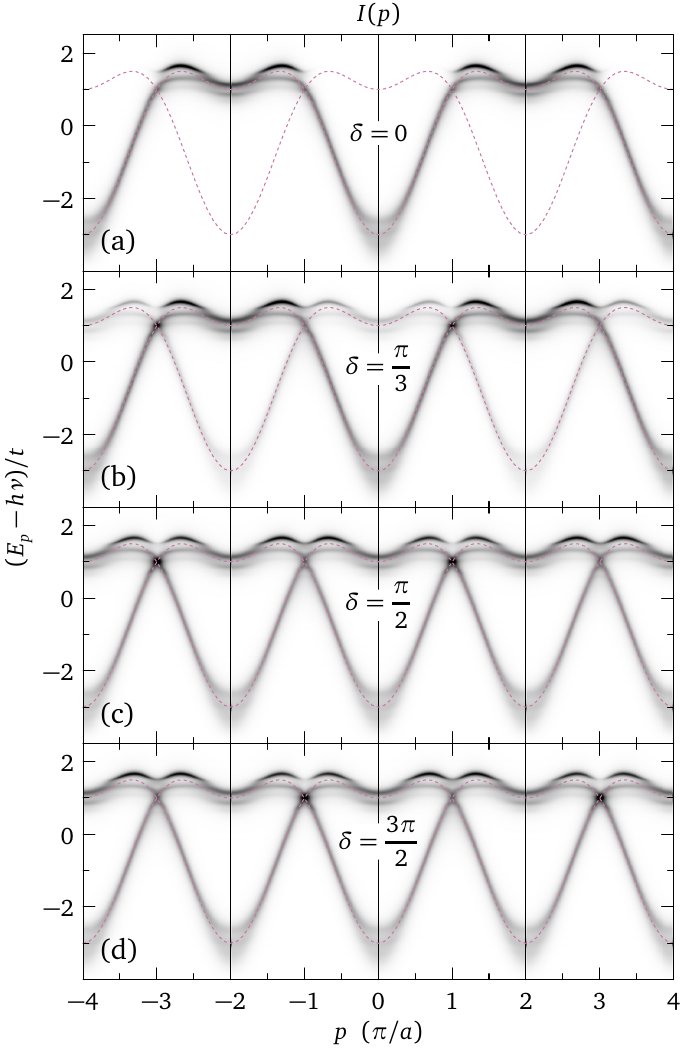}
\caption{\label{fig:matrix-element}
Photoemission intensity versus photoelectron wavevector $p$ for different values of the final-state phase shift $\delta$ and assuming $|\vec{\epsilon}\cdot\vec{p}|^2=1$. The electron-phonon parameters are the same as in Fig.~\ref{fig:case3}, with $f=1$.
}
\end{figure}

For the one-dimensional model defined in Fig.~\ref{fig:model}(a), we set $\tau_1=0$, $\tau_2=1/2$, $\delta_1=0$, and $\delta_2=\delta$. With this and the eigenvectors given in Eq.~(\ref{eq:u}), Eq.~(\ref{eq:ME-tb}) gives
\begin{equation}
	M_{p\pm}=\begin{cases}
	\frac{1\mp e^{-i\delta}\mathrm{sign}(\sin(p/2))}{\sqrt{2}} & \text{\footnotesize Physical labeling}\\[1em]
	\frac{1\mp e^{-i\delta}\mathrm{sign}(\cos(p/2))}{\sqrt{2}} & \text{\footnotesize Numerical labeling}.
	\end{cases}
\end{equation}
The combinations of matrix elements appearing in Eq.~(\ref{eq:I(q)-split}) follow as
\begin{equation}\label{eq:M2}\begin{cases}\begin{aligned}
	|M_{p\pm}|^2 &= 1\mp \mathrm{sign}(\sin(p/2))\cos(\delta)\\[0.5em]
	M^{}_{p+}M^*_{p-} &= i\,\mathrm{sign}(\sin(p/2))\sin(\delta)
\end{aligned}\end{cases}\end{equation}
for the physical labeling, and similarly for the numerical one. If $\delta=0$, only diagonal spectral functions show up in the photoemission signal. The $|M_{p\pm}|^2$ are either equal to $2$ or to zero depending on whether $p$ lies in an even or odd Brillouin zone, being mutually exclusive, i.e., $|M_{p+}|^2$ vanishes whenever $|M_{p-}|^2$ doesn't and conversely. Hence the photoemission is blind to one of the bands in each Brillouin zone. The consequence is that $I(p)$ ``unfolds'' the bands into a twice enlarged Brillouin zone, effectively hiding the band crossing [Fig.~\ref{fig:matrix-element}(a)]. This extreme case illustrates the notion that for the photoemission intensity to be only sensitive to diagonal spectral functions, the matrix element must vanish for all bands but one.

If $\delta\neq0$, we see from Eqs.~(\ref{eq:M2}) and (\ref{eq:I(q)-split}) that only the \emph{imaginary} parts of the off-diagonal spectral functions contribute to $I(q)$, whereas only the real parts are contributing to $\sum_{nn'}A_{nn'}(k,E)$. As $\delta$ grows, the photoemission displays both bands with $\delta$-dependent weights, as well as a contribution from the imaginary off-diagonal spectral function that is added or subtracted depending on the Brillouin zone index. Hence the hybridization at the crossing shows either constructive or destructive ``interference'' and is $4\pi$-periodic [Fig.~\ref{fig:matrix-element}(b)]. Upon reaching $\delta=\pi/2$, both bands appear with equal weights and the difference between intensities at the crossing within even and odd zones is maximal [Fig.~\ref{fig:matrix-element}(c)]. This difference is reversed at $\delta=3\pi/2$ as expected from Eq.~(\ref{eq:M2}) [Fig.~\ref{fig:matrix-element}(d)].

Even if based on a toy model for the final state, the results of this section illustrate how the matrix elements can conspire to either conceal or print on the photoemission map parts of the information contained in the spectral-function matrix. Interestingly, the simulations also suggest that knowledge may possibly be extracted from these maps by comparing symmetry-equivalent crossing points. Within the model, due to the symmetric location of the crossing, we have $\Sigma_{11}=\Sigma_{22}$ at $k=\pi/a$ and consequently $A_{11}=A_{22}$. Thanks to this symmetry, the difference between the photoemission intensities at $p=\pi/a$ and $p=-\pi/a$ is directly proportional to $\mathrm{Im}\,A_{12}(\pi/a,E)$, while the sum is proportional to $A_{11}(\pi/a,E)$.

\section{Conclusion}
\label{sec:conclusion}

The mean-field electronic eigenstates of materials are mixed by the many-body interactions, resulting in off-diagonal self-energies. It was recently shown that the extraction of these self-energy components from experimental data is hindered by the interplay with the photoemission matrix elements \cite{Yam-2025}. Off-diagonal self-energies go hand in hand with off-diagonal spectral functions. Here we have found that the latter are a substantial part of the photoemission signal near band crossings. Therefore, extracting off-diagonal self-energies near crossings must take into account these unfamiliar spectral functions in addition to the matrix elements.

When empirical or simplified microscopic models of self-energy are employed in multiband systems to simulate photoemission intensities, they should deliver predictions that are invariant under random reshuffling of the band indices at each momentum. To achieve this, the models must either take a full self-energy matrix independent of the band indices, or introduce assumptions at the level of the orbital basis. This approach was followed in Ref.~\cite{Tamai-2019}, where the off-diagonal dynamical mean-field self-energies in the band basis were deduced assuming a diagonal self-energy matrix in the orbital basis. We have presented an orbital-based model for the electron-phonon self-energy on a tight-binding lattice.

Self-energies due to various interactions in real materials can be approached from first principles using perturbation theory, and in models of correlated electrons using a variety of methods. The off-diagonal self-energies are often left out of such calculations and the resulting photoemission intensities may therefore be unreliable near band crossings. This issue could be avoided at the cost of slightly longer calculations, as including off-diagonal self-energies and spectral functions does not change the algorithmic complexity of these approaches.

The spectral functions and the photoemission matrix elements jointly vary under a change of basis, leaving the photoemission intensity invariant. A meaningful prediction of the intensity must therefore include the matrix elements evaluated in the same basis as the spectral functions. We have seen in a simple model that the relative weights of the spectral-function components respond strongly to subtle changes in the photoelectron final state. Although this sensitivity affects the intensities---not the energies and dispersion---of features in the photoemission map, the extraction of self-energies relies on a proper assignment of the relative spectral-functions amplitudes and remains therefore a challenge.

\begin{acknowledgements}
I am grateful to A. Bare\~{n}o, F. Baumberger, A. Tamai, and T. P. van Waas for stimulating discussions.
Claude Sonnet 5 (Anthropic) was prompted to identify citation gaps in a pre-final version of the paper.
\end{acknowledgements}

\appendix

\section{Golden-rule formula for photoemission}
\label{app:I(p)}

We consider a many-electron system with Hamiltonian $H$. Let $|a;N\rangle$ be the $N$-electron eigenstates of $H$ with energies $E^N_a$. Within the golden-rule framework, the absorption of a photon with frequency $\nu$ induces a transition from eigenstate $|a;N\rangle$ to another eigenstate $|b;N\rangle$ differing by an energy $h\nu$. The transition rate at leading order (Born approximation) in the light-matter coupling $V$ is
\begin{equation}\label{eq:Gamma_a->b}
	\Gamma_{a\to b}=\frac{2\pi}{\hbar}|\langle b;N|V|a;N\rangle|^2
	\delta\left(E^N_a+h\nu-E^N_b\right).
\end{equation}
While Eq.~(\ref{eq:Gamma_a->b}) gives the transition rate between a particular pair of eigenstates, the equilibrium photoemission signal at temperature $T$ will pick a thermal ensemble of transitions from all possible initial states, weighted by the Boltzmann probability $e^{-E^N_a/(k_{\mathrm{B}}T)}/Z$, $Z=\sum_a e^{-E^N_a/(k_{\mathrm{B}}T)}$, to all possible final states consistent with the conservation of energy enforced by the delta function.

The light-matter coupling may be written generally as $V=\sum_{\beta\alpha}\Delta_{\beta\alpha}c^{\dagger}_{\beta}c^{}_{\alpha}$, where $\alpha$ and $\beta$ are indices running over a complete basis of \emph{one}-electron states, $c^{\dagger}_{\beta}$ and $c^{}_{\alpha}$ being the corresponding creation and annihilation operators and $\Delta_{\beta\alpha}$ the matrix element of the light-matter interaction operator between these one-electron states. The sudden approximation consists in assuming that the final state of the transition is a product state of a one-photoelectron state and a $N-1$-electron eigenstate of $H$. The detector measures the direction and energy of the photoelectron, which amounts to measuring its three-dimensional wavevector $\vec{p}$. Writing $c^{\dagger}_{\vec{p}}$ the creation operator for the photoelectron state (which doesn't need to be specified in detail here), the sudden approximation reads $|b;N\rangle\approx c^{\dagger}_{\vec{p}}|b;N-1\rangle$ and $E^N_b\approx E_{\vec{p}}+E^{N-1}_b$ with $E_{\vec{p}}=\hbar^2p^2/(2m_e)$. Note that $|b;N\rangle$ and $|b;N-1\rangle$ are different eigenstates of $H$, although we use the same letter $b$. Within this approximation, the transition matrix element reduces to
\begin{equation}
	\langle b;N|V|a;N\rangle\approx\sum_{\beta\alpha}\Delta_{\beta\alpha}
	\langle b;N-1|c^{}_{\vec{p}}c^{\dagger}_{\beta}c^{}_{\alpha}|a;N\rangle.
\end{equation}
Importantly, the photoelectron state created by $c^{\dagger}_{\vec{p}}$ must belong to the basis of one-electron states created by $c^{\dagger}_{\beta}$, such that anti-commutation relations apply to these operators and $c^{}_{\vec{p}}c^{\dagger}_{\beta}c^{}_{\alpha}=\delta_{\beta\vec{p}}c^{}_{\alpha}+c^{\dagger}_{\beta}c^{}_{\alpha}c^{}_{\vec{p}}$. It is natural to assume that the photoelectron state is not occupied in any of the $N$-electron states $|a;N\rangle$ that contribute to the thermal ensemble with a non-negligible Boltzmann weight. With the additional condition $c_{\vec{p}}|a;N\rangle=0$, the matrix element simplifies to
\begin{equation}
	\langle b;N|V|a;N\rangle\approx\sum_{\alpha}\Delta_{\vec{p}\alpha}
	\langle b;N-1|c^{}_{\alpha}|a;N\rangle.
\end{equation}
Collecting everything, we find the photoemission intensity $I(\vec{p})$ as
\begin{multline}\label{eq:I-ab}
	I(\vec{p})=\frac{2\pi}{\hbar}\sum_{\alpha\beta}\Delta^{}_{\vec{p}\alpha}
	\Delta^*_{\vec{p}\beta}\frac{1}{Z}\sum_{ab}e^{-E^N_a/(k_{\mathrm{B}}T)}\\
	\times\langle a;N|c^{\dagger}_{\beta}|b;N-1\rangle
	\langle b;N-1|c^{}_{\alpha}|a;N\rangle\\
	\times\delta\left(E^N_a+h\nu-E_{\vec{p}}-E^{N-1}_b\right).
\end{multline}
The expression including and following $\frac{1}{Z}\sum_{ab}\cdots$ gives the Lehmann spectral function of the lesser Green's function $G^{<}_{\alpha\beta}(t)$ \cite{Mattuck-1992, Berthod-2018} (see Appendix~\ref{app:G><R}), which leads to Eq.~(\ref{eq:I(p)}) of the main text.

In a thermal ensemble, the lesser spectral function $A^{<}_{\alpha\beta}(E)$ and the spectral function $A_{\alpha\beta}(E)$ of the retarded Green's function $G^{R}_{\alpha\beta}(t)$ are related by $A^{<}_{\alpha\beta}(E)=A_{\alpha\beta}(E)f(E)$, where $f(E)$ is the Fermi distribution function (App.~\ref{app:G><R}). Equation~(\ref{eq:I-ab}) may also be recast as
\begin{multline}
	I(\vec{p})=\frac{2\pi}{\hbar}
	\frac{1}{Z}\sum_{ab}e^{-E^N_a/(k_{\mathrm{B}}T)}\big|\big\langle b;N-1\big|
	{\textstyle\sum_{\alpha}\Delta_{\vec{p}\alpha}c_{\alpha}}
	\big|a;N\big\rangle\big|^2\\\times\delta\left(E^N_a+h\nu-E_{\vec{p}}-E^{N-1}_b\right),
\end{multline}
which emphasizes that $I(\vec{p})$ is real and positive, consistently with Eq.~(\ref{eq:Gamma_a->b}).

\section{Green's functions and spectral functions}
\label{app:G><R}

The greater, lesser, and retarded single-particle Green's functions are defined as follows:
\begin{subequations}\begin{align}
	G^>_{\alpha\beta}(t) &= -\frac{i}{\hbar}\mathrm{Tr}\,\rho
	c^{}_{\alpha}(t)c^{\dagger}_{\beta}\\
	G^<_{\alpha\beta}(t) &= +\frac{i}{\hbar}\mathrm{Tr}\,\rho
	c^{\dagger}_{\beta}c^{}_{\alpha}(t)\\
	G^R_{\alpha\beta}(t) &= \theta(t)\left[
	G^>_{\alpha\beta}(t)-G^<_{\alpha\beta}(t)\right],
\end{align}\end{subequations}
where $\rho=\rho^{\dagger}$ is the density matrix characterizing the state of the many-particle quantum system, normalized such that $\mathrm{Tr}\,\rho=1$, and $\theta(t)$ is the Heaviside step function. The operators evolve in time according to $c_{\alpha}(t)=e^{iHt/\hbar}c_{\alpha}e^{-iHt/\hbar}$ with $H$ the many-particle Hamiltonian. We introduce the set $\{|a\rangle\}$ of many-particle eigenstates of $H$, defined by $H|a\rangle=E_a|a\rangle$, use the cyclic property of the trace, and insert a resolution of the identity in the form $\sum_b|b\rangle\langle b|$, to arrive at
\begin{align*}
	G^>_{\alpha\beta}(t)&=-\frac{i}{\hbar}\mathrm{Tr}\,
	c^{}_{\alpha}(t)c^{\dagger}_{\beta}\rho\\
	&=-\frac{i}{\hbar}\sum_a\langle a|
	e^{iHt/\hbar}c_{\alpha}e^{-iHt/\hbar}c^{\dagger}_{\beta}\rho|a\rangle\\
	&=-\frac{i}{\hbar}\sum_{ab}e^{i(E_a-E_b)t/\hbar}\langle a|
	c_{\alpha}|b\rangle\langle b|c^{\dagger}_{\beta}\rho|a\rangle\\
	G^<_{\alpha\beta}(t)&=+\frac{i}{\hbar}\mathrm{Tr}\,
	c^{}_{\alpha}(t)\rho c^{\dagger}_{\beta}\\
	&=+\frac{i}{\hbar}\sum_{ab}e^{i(E_a-E_b)t/\hbar}
	\langle a|c_{\alpha}|b\rangle\langle b|\rho c^{\dagger}_{\beta}|a\rangle.
\end{align*}
Here we work in the Fock space, where the states $|a\rangle$ and $|b\rangle$ cover all possible total particle numbers $N$. The specialization to a fixed $N$ is straightforward. We do not shift the energies by $-\mu N$, though; this can always be made in the final expressions, by replacing $E_a$ by $E_a-\mu N_a$. A Fourier transformation from time to frequency yields
\begin{subequations}\begin{align}
	G^>_{\alpha\beta}(\omega) &= -2\pi i\, A^>_{\alpha\beta}(\hbar\omega)\\
	G^<_{\alpha\beta}(\omega) &= +2\pi i\, A^<_{\alpha\beta}(\hbar\omega)\\
	\label{eq:GRversusA}
	G^R_{\alpha\beta}(\omega) &= \int_{-\infty}^{\infty}dE\,
	\frac{A_{\alpha\beta}(E)}{\hbar\omega-E+i0^+},
\end{align}\end{subequations}
where the various spectral functions are
\begin{subequations}\label{eq:A><R}\begin{align}
	\label{eq:A>}
	A^>_{\alpha\beta}(E)&=\sum_{ab}
	\langle a|c_{\alpha}|b\rangle\langle b|c^{\dagger}_{\beta}\rho|a\rangle
	\delta(E+E_a-E_b)\\
	\label{eq:A<}
	A^<_{\alpha\beta}(E)&=\sum_{ab}
	\langle a|c_{\alpha}|b\rangle\langle b|\rho c^{\dagger}_{\beta}|a\rangle
	\delta(E+E_a-E_b)\\
	\label{eq:A}
	A_{\alpha\beta}(E)&=A^>_{\alpha\beta}(E)+A^<_{\alpha\beta}(E).
\end{align}\end{subequations}
The sum rule of the total spectral functions follows directly from these definitions, the anti-commutation relations of the fermion operators, and the normalization of the density matrix:
\begin{align}
	\nonumber
	\int_{-\infty}^{\infty}dE\,A_{\alpha\beta}(E)&=
	\sum_{ab}\langle a|c_{\alpha}|b\rangle\langle b|
	c^{\dagger}_{\beta}\rho+\rho c^{\dagger}_{\beta}|a\rangle\\
	\nonumber
	&=\mathrm{Tr}\,c^{}_{\alpha}c^{\dagger}_{\beta}\rho
	+\mathrm{Tr}\,c^{}_{\alpha}\rho c^{\dagger}_{\beta}\\
	\nonumber
	&=\mathrm{Tr}\,\rho c^{}_{\alpha}c^{\dagger}_{\beta}
	+\mathrm{Tr}\,\rho c^{\dagger}_{\beta}c^{}_{\alpha}\\
	&=\delta_{\alpha\beta}\mathrm{Tr}\,\rho=\delta_{\alpha\beta}.
\end{align}
If the state of the quantum system is stationary, i.e., the density matrix commutes with $H$, the states $|a\rangle$ can be taken as common eigenstates of $H$ and $\rho$ and $\rho|a\rangle=\rho_a|a\rangle$ with real eigenvalues $\rho_a$. This applies, for instance, in a thermal ensemble where $\rho_a=e^{-E_a/(k_{\mathrm{B}}T)}/\sum_a e^{-E_a/(k_{\mathrm{B}}T)}$. In the stationary case, the spectral functions are Hermitian, $A^{>,<}_{\alpha\beta}(E)=[A^{>,<}_{\beta\alpha}(E)]^*$, as can be seen directly from the definitions. This allows one to relate the total spectral function and the retarded Green's function using
\begin{align*}
	&G^R_{\alpha\beta}(\omega)-[G^R_{\beta\alpha}(\omega)]^*=\\
	&\quad= \int_{-\infty}^{\infty}dE\,\left[
	\frac{A_{\alpha\beta}(E)}{\hbar\omega-E+i0^+}
	-\frac{[A_{\beta\alpha}(E)]^*}{\hbar\omega-E-i0^+}\right]\\
	&\quad=\int_{-\infty}^{\infty}dE\,A_{\alpha\beta}(E)(-2\pi i)\delta(\hbar\omega-E)\\
	&\quad=-2\pi i\, A_{\alpha\beta}(\hbar\omega),
\end{align*}
which leads to Eq.~(\ref{eq:A-GR}). In a stationary state, the diagonal spectral functions are seen from Eqs.~(\ref{eq:A>}) and (\ref{eq:A<}) to be real and positive. One can also readily see that $\sum_{\alpha\beta}A^{>,<}_{\alpha\beta}(E)$ is real and positive, since $\sum_{\alpha}c_{\alpha}$ and $\sum_{\beta}c^{\dagger}_{\beta}$ are conjugate operators:
\begin{equation*}
	\sum_{\alpha\beta}A_{\alpha\beta}(E)=\sum_{ab}\left(\rho_a+\rho_b\right)
	\big|\big\langle a\big|
	{\textstyle\sum_{\alpha}c_{\alpha}}
	\big|b\big\rangle\big|^2\delta(E+E_a-E_b).
\end{equation*}

For a thermal ensemble, the only difference between the expressions of $A^>_{\alpha\beta}(E)$ and $A^<_{\alpha\beta}(E)$ is that each element in the sum over states has a weight proportional to $e^{-E_a/(k_{\mathrm{B}}T)}$ in the former, while in the latter the weight is proportional to $e^{-E_b/(k_{\mathrm{B}}T)}$. Since $E_a=E_b-E$ is enforced by the energy conservation, the former weight can be rewritten as $e^{(E-E_b)/(k_{\mathrm{B}}T)}$. This immediately shows that $A^>_{\alpha\beta}(E)=e^{E/(k_{\mathrm{B}}T)}A^<_{\alpha\beta}(E)$. Considering Eq.~(\ref{eq:A}), one concludes that $A^<_{\alpha\beta}(E)=A_{\alpha\beta}(E)f(E)$ with $f(E)=[e^{E/(k_{\mathrm{B}}T)}+1]^{-1}$.

We finally show that Eq.~(\ref{eq:A<}) coincides with the expression entering the photoemission intensity if the number of particles is fixed to $N$. We first exchange $a$ and $b$ and use the parity of the Dirac $\delta$ function:
\begin{align*}
	A^<_{\alpha\beta}(E)&=\sum_{ab}
	\langle b|c_{\alpha}|a\rangle\langle a|\rho c^{\dagger}_{\beta}|b\rangle
	\delta(E+E_b-E_a)\\
	&=\sum_{ab}
	\langle a|\rho c^{\dagger}_{\beta}|b\rangle\langle b|c_{\alpha}|a\rangle
	\delta(E_a-E-E_b).
\end{align*}
We then use the fact that $\langle a|\rho=\frac{1}{Z}e^{-E_a/(k_{\mathrm{B}}T)}\langle a|$ in a thermal ensemble and we further impose that the state $|a\rangle$ has exactly $N$ particles:
\begin{align*}
	A^<_{\alpha\beta}(E)=\frac{1}{Z}\sum_{ab}e^{-E_a^N/(k_{\mathrm{B}}T)}
	\langle a;N|c^{\dagger}_{\beta}|b\rangle\langle b|c_{\alpha}|a;N\rangle\\
	\times\delta\left(E^N_a-E-E_b\right).
\end{align*}
Since $c_{\alpha}|a;N\rangle$ is a state with $N-1$ particles, the matrix element $\langle b|c_{\alpha}|a;N\rangle$ vanishes unless the state $|b\rangle$ has exactly $N-1$ particles, which establishes the connection with Eqs.~(\ref{eq:I-ab}) and (\ref{eq:I(p)}).

\section{Self-consistent exchange approximation for the electron-phonon self-energy}
\label{app:sce}

\begin{figure}[tb]
\includegraphics[width=\columnwidth]{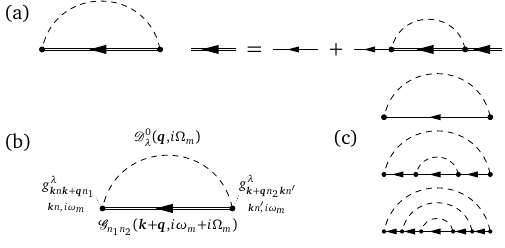}
\caption{\label{fig:sce}
(a) Self-consistent exchange approximation. The single and double lines represent the noninteracting and interacting fermion propagators, respectively, the dashed lines represent the phonon propagator, and the dots represent the electron-phonon coupling. (b) Labeling of the diagram with electron and phonon quantum numbers. (c) Series of rainbow diagrams, which is a subset of the diagrams contained in (a).
}
\end{figure}

The self-consistent exchange approximation is depicted diagrammatically in Fig.~\ref{fig:sce}. This approximation generates an infinite series of non-crossing terms including, in particular, the series of rainbow diagrams [Fig.~\ref{fig:sce}(c)]. We evaluate the self-consistent diagram using the finite-temperature Matsubara formalism, where $i\omega_m$ and $i\Omega_m$ are fermionic and bosonic Matsubara frequencies, respectively. The propagator for the noninteracting phonon of frequency $\omega_{\vec{q}\lambda}$ is
\begin{equation}
	\mathscr{D}_0^{\lambda}(\vec{q},i\Omega_m)=
	\frac{1}{i\Omega_m-\hbar\omega_{\vec{q}\lambda}}-
	\frac{1}{i\Omega_m+\hbar\omega_{\vec{q}\lambda}}.
\end{equation}
Direct translation of the diagram gives
\begin{multline}
	\Sigma_{nn'}(\vec{k},i\omega_m)=-k_{\mathrm{B}}T\sum_{i\Omega_m}
	\frac{1}{N}\sum_{\vec{q}\lambda n_1n_2}
	g^{\lambda}_{\vec{k}n\vec{k}+\vec{q}n_1}
	\mathscr{D}_0^{\lambda}(\vec{q},i\Omega_m)\\
	\times\mathscr{G}_{n_1n_2}(\vec{k}+\vec{q},i\omega_m+i\Omega_m)
	g^{\lambda}_{\vec{k}+\vec{q}n_2\vec{k}n'},
\end{multline}
where $N$ is the number of wavevectors $\vec{q}$ and the minus sign occurs because the diagram is of first order in the phonon-mediated electron-electron interaction. In order to evaluate the sum over the bosonic frequencies $i\Omega_m$, we use the spectral representation, Eq.~(\ref{eq:GRversusA}), which in the present context reads
\begin{equation}
	\mathscr{G}_{n_1n_2}(\vec{k},i\omega_m)=\int_{-\infty}^{\infty}
	dE'\,\frac{A_{n_1n_2}(\vec{k},E')}{i\omega_m-E'}.
\end{equation}
Standard summation techniques \cite{Mahan-2000, Berthod-2018} then yield
\begin{multline*}
	-k_{\mathrm{B}}T\sum_{i\Omega_m}\left(
	\frac{1}{i\Omega_m-\hbar\omega_{\vec{q}\lambda}}-
	\frac{1}{i\Omega_m+\hbar\omega_{\vec{q}\lambda}}\right)
	\frac{1}{i\omega_m+i\Omega_m-E'}\\=
	\frac{f(E')+b(\hbar\omega_{\vec{q}\lambda})}
	{i\omega_m+\hbar\omega_{\vec{q}\lambda}-E'}+
	\frac{1-f(E')+b(\hbar\omega_{\vec{q}\lambda})}
	{i\omega_m-\hbar\omega_{\vec{q}\lambda}-E'}.
\end{multline*}
Thus we arrive at Eq.~(\ref{eq:Sigma}), after the analytic continuation $i\omega_m\to E+i0^+$.

While it is tempting to regard $-\mathrm{Im}\,\Sigma_{nn'}(\vec{k},E)$ as a scattering rate from the Bloch state $(\vec{k}n')$ to the Bloch state $(\vec{k}n)$, this ``single-particle'' interpretation is not satisfactory. First, the energy $E$ is not restricted to the band energies $\varepsilon_{\vec{k}n'}$ or $\varepsilon_{\vec{k}n}$, or their difference, but is arbitrary. Second, $-\mathrm{Im}\,\Sigma_{nn'}(\vec{k},E)$ can be negative for $n\neq n'$. An interpretation of Eq.~(\ref{eq:Sigma}) may be formulated as follows. Let us assume that the state of the $N$-electron system is one of the many-body Hamiltonian eigenstates $|a\rangle$ with energy $E_a$ and that an electron is injected as a Bloch wave $(\vec{k}n')$, producing an $N+1$-electron state that is no longer an Hamiltonian eigenstate. Not being an eigenstate, the $N+1$ state has no well-defined energy and possesses amplitudes distributed over all (many-body) eigen-energies $E_b$. Each one of these amplitudes evolves according to the unitary many-body dynamics. After a while, an electron is removed as a Bloch wave $(\vec{k}n)$ and the resulting $N$-electron state $c^{}_{\vec{k}n}e^{-iHt/\hbar}c^{\dagger}_{\vec{k}n'}|a\rangle$ is projected on the unperturbed initial eigenstate $e^{-iHt/\hbar}|a\rangle$. Considering all time intervals $t$ and moving to the frequency domain, this overlap vanishes except for intermediate eigenstates $|b\rangle$ with energy $E_b$ satisfying $E_a+E=E_b$. Hence $\Sigma_{nn'}(\vec{k},E)$ characterizes transitions between two Hamiltonian eigenstates $|a\rangle$ and $|b\rangle$ with energy difference $E_b-E_a=E$, mediated by the addition of the Bloch electron $(\vec{k}n')$ and removal of the Bloch electron $(\vec{k}n)$. What we just described actually applies to the \emph{greater} self-energy. A similar process starting with the removal of the Bloch electron $(\vec{k}n')$ and ending with the addition of the Bloch electron $(\vec{k}n)$ gives the \emph{lesser} self-energy, while the retarded self-energy sums both of them. As the minimal energy required for adding an electron is the chemical potential $\mu$, the greater self-energy is mostly non-zero for $E>\mu$, up to thermal effects [second term in Eq.~(\ref{eq:Sigma})]. Conversely, the lesser self-energy deals with removing an electron (adding a hole) and is mostly non-zero for $E<\mu$.

Equation~(\ref{eq:Sigma}) prompts one to define a generalized dimensionless ``$\alpha^2F$'' electron-phonon coupling function as
\begin{multline*}
	\alpha^2F_{nn'}(\vec{k},E,\Omega)=\frac{1}{N}\sum_{\vec{q}\lambda n_1n_2}
	g^{\lambda}_{\vec{k}n\vec{k}+\vec{q}n_1}g^{\lambda}_{\vec{k}+\vec{q}n_2\vec{k}n'}\\ \times
	A_{n_1n_2}(\vec{k}+\vec{q},E)\delta(\Omega-\hbar\omega_{\vec{q}\lambda}),
\end{multline*}
in terms of which the self-energy takes the form
\begin{multline*}
	\Sigma_{nn'}(\vec{k},E)=\int_0^{\infty}d\Omega\int_{-\infty}^{\infty}dE'\,
	\alpha^2F_{nn'}(\vec{k},E',\Omega)\\ \times
	\left[\frac{f(E')+b(\Omega)}{E+\Omega-E'+i0^+}+
	\frac{1-f(E')+b(\Omega)}{E-\Omega-E'+i0^+}\right].
\end{multline*}
Note that $\alpha^2F_{nn'}$ is in general complex-valued and Hermitian: $\alpha^2F_{nn'}^{}=\alpha^2F_{n'n}^*$. By analogy with the traditional electron-phonon theory of isotropic single-band systems, one can then define a generalized dimensionless coupling constant
\begin{equation*}
	\lambda^{\mathrm{sc}}_{nn'}(\vec{k},E)=2\mathrm{Re}\,\int_0^{\infty}d\Omega\,
	\frac{\alpha^2F_{nn'}(\vec{k},E,\Omega)}{\Omega},
\end{equation*}
where the superscript indicates that this definition uses the self-consistent spectral functions. At a crossing between two bands $n_c$ and $n'_c$ occurring at wavevector $\vec{k}_c$ and energy $E_c$, all intra- and inter-band coupling constants for this pair of bands are identical, which provides a unique measure of the interaction strength at this band crossing:
\begin{equation*}
	\lambda^{\mathrm{sc}}_c=2\int_0^{\infty}d\Omega\,\frac{\alpha^2F_{n_cn_c}(\vec{k}_c,E_c,\Omega)}{\Omega}.
\end{equation*}
In the one-dimensional model of Fig.~\ref{fig:model}, the crossing occurs at $k_c=\pi/a$ and $E_c=-t$. For the self-energy Eq.~(\ref{eq:Sigma0}) evaluated at first order, we deduce the coupling constant at the crossing:
\begin{equation}\label{eq:lambdac}
	\lambda_c=\frac{2}{\hbar\omega_0}\frac{1}{N}\sum_{q\pm}g_{k_c+,k_c+q\pm}g_{k_c+q\pm,k_c+}
	\delta\left(E_c-\varepsilon_{k_c+q\pm}\right).
\end{equation}
We use this expression in Figs.~\ref{fig:case2}, \ref{fig:case3} and \ref{fig:case4}, in order to present simulations based on different functions $g_{knk'n'}$, while keeping the overall coupling strength measured by $\lambda_c$ fixed.

\end{document}